\documentclass[acmsmall,screen,nonacm]{acmart}
\usepackage{booktabs}
\usepackage{tabularx}
\usepackage{amsmath}
\usepackage{xspace}
\usepackage{tikz}
\usetikzlibrary{positioning,arrows.meta}
\setcopyright{none}
\renewcommand\footnotetextcopyrightpermission[1]{}

\usepackage{enumitem}
\theoremstyle{acmplain}
\newcommand{\presultname}{}
\newtheorem*{presultinner}{\presultname}
\newenvironment{presult}[1]{\renewcommand{\presultname}{#1}\begin{presultinner}}{\end{presultinner}}
\newtheorem{alemma}{Lemma}[section]

\newtheorem{acorollary}[alemma]{Corollary}
\newtheorem{aproposition}[alemma]{Proposition}
\newtheorem{atheorem}[alemma]{Theorem}
\theoremstyle{acmdefinition}
\newtheorem{adefinition}[alemma]{Definition}
\newtheorem{aexample}[alemma]{Example}
\newtheorem{aremark}[alemma]{Remark}

\newcommand{\dn}{{\downarrow}}
\newcommand{\up}{{\uparrow}}
\newcommand{\Inc}{\mathrm{Inc}}
\newcommand{\mx}{\max}
\newcommand{\E}{\mathbb{E}}
\newcommand{\Prob}{\Pr}
\newcommand{\Bin}{\mathrm{Bin}}
\newcommand{\Dec}{\mathrm{Dec}}
\newcommand{\Res}{\mathrm{Res}}
\newcommand{\src}{\mathrm{src}}
\newcommand{\tgt}{\mathrm{tgt}}
\newcommand{\impl}{\textsuperscript{\upshape\textsc{key}}}

\begin{document}

\title{Self-Induced Livelock in LLM Agent Harnesses}

\author{Xin Xu}
\affiliation{\institution{Carnegie Mellon University}\city{Pittsburgh}\state{PA}\country{USA}}
\email{xuxin@cmu.edu}
\author{Yuxiang Liu}
\affiliation{\institution{San Francisco State University}\city{San Francisco}\state{CA}\country{USA}}
\author{Yang Liu}
\affiliation{\institution{San Francisco State University}\city{San Francisco}\state{CA}\country{USA}}
\author{Jiayu Lu}
\affiliation{\institution{Carnegie Mellon University}\city{Pittsburgh}\state{PA}\country{USA}}

\begin{abstract}
A coding agent can read the right files yet never see them together. Its harness calls the language model
and runs its tools. To shorten the conversation, the harness replaces older messages with a summary.
This compaction can discard a file the model needs. Reading it again can trigger another compaction
that discards a different file. We replaced the model with a script that reads missing files and acts
as soon as they are present. We call a cycle that traps even this script a self-induced livelock.
Our analysis shows when a summary's list of completed steps leaves too little space for the next step.
From harness code and request sizes measured in a calibration run, we predicted which settings would
let the script finish. Predictions registered before testing new file counts or sizes matched 60 of 62 outcomes.
We reproduced loops in six released harnesses at selected settings.
Four kept looping until our timers expired (180 seconds in the pi harness).
The other two hit limits on agent steps or retries after oversized requests.
In one run the Hermes harness sent 132 million input tokens (word fragments) without a result.
Our monitor looks for new text from unseen tool calls or writes with a new combination of tool and arguments.
On held-out settings it stopped all 48 scripted loops. It let all 48 control runs finish.
It forwarded 86.8\% to 99.8\% fewer tokens on loops than unguarded runs.
Separately, we varied the size at which pi compacts. The reference was pi's size estimate after the
script's last read. GPT-5-mini looped until stopped in 11 of 40 runs below that reference and none of 40 above it.
Across 20 harnesses, a language model classified 2{,}452 of 6{,}011 issue reports as loop-related.
Their share of all issues more than doubled from 2025Q1 to 2026Q3.
After each of 46 changes to loop limits with at least three weeks of follow-up, users reported the targeted loop type.
\end{abstract}


\maketitle

\section{Introduction}
\label{sec:intro}

A coding agent can read every file it needs and still never see them together.
Its \emph{harness} calls a large language model (LLM), runs the tools it requests and adds their results
to the conversation for the next call. Over hundreds of calls the conversation can outgrow the
\emph{context window}, the maximum amount of text the model can handle per call. Size is measured in
tokens, typically pieces of words. To reserve space for a reply, a harness may shorten the conversation
well before it fills the window.

Consider pi, one of the six open-source harnesses we test. A script must see three files together to
write a result. By the script's token count, the full request takes 25{,}322 tokens,
well within the configured 40k-token window. Yet pi never sends it. To leave space for the reply,
pi subtracts a reserve from the window. The result is the \emph{trigger}, the size above which pi
shortens the conversation. Here it is $40{,}000 - 16{,}384 = 23{,}616$ tokens.
After the third read pi's own estimate reaches 25{,}303 tokens. It asks a model (the \emph{summariser}) to replace older messages with a summary.
This is \emph{compaction}. The recent messages kept verbatim form the \emph{tail}. With a 20{,}000-token
tail, pi keeps the last two files. The summary omits the contents of the first. Reading that file again triggers compaction and evicts
another file. In 180 seconds pi performed 2{,}731 compactions and 2{,}730 repeated reads
without a write (\S\ref{sec:repro}).

We call this a \emph{livelock}. In concurrency, two processes can keep reacting to each other without
advancing, like two people repeatedly stepping aside in the same direction. Here compaction provokes
a read and the read provokes compaction. Each operation succeeds in isolation.
To isolate the harness's role, we use a \emph{cooperative model}, a script that fetches missing inputs,
acts as soon as they are present, never invents content and never quits early.
Progress means completing a subgoal such as writing the result. A livelock has endless model calls but
only finitely many completions. It is \emph{self-induced} if even the cooperative model gets stuck.
Our experiments observe finite runs, so we check for persistent cycles up to specified limits
(\S\ref{sec:criteria}).

Local safeguards, or \emph{guards}, missed these cycles for three reasons.
The tested configurations of the pi and Codex CLI harnesses lacked effective limits on compactions.
In the OpenClaw harness each recovery from an oversized request
was attempt 1 of 3 because the first successful reply reset the count. A guard in Hermes checked
whether compaction freed space, which it did every time in our run.

Prior studies classify agent failures~\cite{islam2026agents,hasan2026breaks},
compare releases with the model fixed~\cite{bensghaier2026blame}, detect failures in
traces~\cite{george2026unsupervised} or predict safety violations~\cite{wang2026probguard}.
We ask whether the harness itself can force a cycle.

Denning calls the pages needed at once the \emph{working set}. If they exceed available memory,
repeated reloads can cause \emph{thrashing}~\cite{denning1968working}. In pi all files fit, yet compaction prevents the write.
ClawVM gives conditions for avoiding page faults (requests for missing data)~\cite{rafique2026clawvm}. We predict whether a script
can finish even if it must reload files. Bounded Loops shows how resets defeat local
limits~\cite{bhardwaj2026bounded}. We identify the replies that reset guards in released harnesses and
test the effect of removing a reset in OpenClaw.

We present the tests first in this summary of our four contributions (Figure~\ref{fig:overview}, Table~\ref{tab:terms}).
\begin{itemize}
  \item \textbf{RQ3 (\S\ref{sec:testing}). Can we predict which configurations let a script finish?}
  Predictions registered before testing new file counts or sizes matched 60 of 62 outcomes.
  We derive the \emph{onset}, the boundary between failure and completion, from code and request
  sizes measured in calibration runs. A run can compact and still finish.
  We reproduced loops in six released harnesses at selected settings.
  Four looped until our timers expired, as in pi above. The other two reached internal limits on
  agent steps or attempts to recover from oversized requests.
  On a separate document comparison task we varied pi's trigger around its estimate after the
  script's last read. GPT-5-mini looped until stopped in 11 of 40 runs below this reference
  and none of 40 above it.

  \item \textbf{RQ4 (\S\ref{sec:governor}). Can a monitor stop loops without interrupting useful work?}
  On held-out settings our monitor, the \emph{governor}, stopped all 48 scripted loops and spared all
  48 controls that finish unguarded. It forwarded 86.8\% to 99.8\% fewer tokens on loops than unguarded runs.
  It stops forwarding requests after repeated compactions without visible progress.
  A tool result counts as progress only if the call identifier is new and previously unseen lines
  supply enough new text. For writes, it checks whether the combination of tool and arguments is new.
  At a low trigger in pi it stopped ten GPT-5-mini runs. Separate unguarded runs on the same inputs succeeded in six
  cases. Each run sampled its own replies. The comparison shows a risk of premature stops
  but cannot measure a false-positive rate.

  \item \textbf{RQ1 (\S\ref{sec:study}). How common are loop reports, and do they persist after fixes?}
  For 46 of 52 changes we could compare equal periods of at least three weeks before and after the change.
  Each had later reports of the targeted loop type. Across 20 harnesses we found 2{,}452 loop-related issues.
  Their share of all issues more than doubled from 2025Q1 to 2026Q3.
  Two language models independently assessed 60 sampled issues. Both traced the loop to the
  harness in 35 cases.

  \item \textbf{RQ2 (\S\ref{sec:model}). When can compaction block the next step?}
  A summary's list of finished subgoals can crowd out the files needed next.
  In pi our mathematical model predicted how many subgoals would finish in 23 of 23 runs.
  When the summariser randomly dropped list entries, the script redid forgotten work.
  We counted rounds of work between compactions to measure the delay. A simulation using the same
  random draws matched the round of completion or cutoff in 28 of 28 runs.
  We derive five checks covering input size, summary growth, size estimates, guard resets and
  lost entries. We map the reproduced loops to the checks they violate.
\end{itemize}

\noindent Appendices~\ref{s:model}--\ref{s:proofs} give proofs, experimental protocols and detailed results.

\section{Background}
\label{sec:background}

A harness can obey every local limit and still repeat the same work indefinitely.

\begin{figure}[t]
\centering
\begin{tikzpicture}[
  font=\footnotesize,
  box/.style={draw, rounded corners=2pt, align=center, text width=2.9cm, minimum height=1.25cm, inner sep=3pt},
  frozen/.style={box, fill=black!8},
  arr/.style={-{Latex[length=2mm]}, semithick},
  node distance=0.7cm and 0.42cm]
\node[box] (study) {\textbf{1 Issue study}\\ (\S\ref{sec:study}) 2{,}452 retained\\ loop-related issues};
\node[box, right=of study] (model) {\textbf{2 Liveness model}\\ (\S\ref{sec:model}) which quantities\\ decide progress};
\node[box, right=of model] (rule) {\textbf{3 Onset rule}\\ (\S\ref{sec:onset}) trigger rule from\\ source + calibration};
\node[box, right=of rule] (sweep) {\textbf{4 Scripted model}\\ (\S\ref{sec:repro}, \S\ref{sec:onset}) reproduce\\ loops, sweep thresholds};
\node[frozen, below=of sweep] (pros) {\textbf{5 Prospective test}\\ (\S\ref{sec:onset}) 62 predictions\\ committed before runs};
\node[frozen, below=of rule] (real) {\textbf{6 Real model}\\ (\S\ref{sec:real}) GPT-5-mini on\\ a fixed grid of settings};
\node[frozen, below=of model] (gov) {\textbf{7 Governor}\\ (\S\ref{sec:governor}) frozen, then\\ held-out configurations};
\draw[arr] (study) -- (model);
\draw[arr] (model) -- (rule);
\draw[arr] (rule) -- (sweep);
\draw[arr] (sweep.south) -- (pros.north);
\draw[arr] (sweep.south) -- ([yshift=-4.5mm]sweep.south) -| (real.north);
\draw[arr] (sweep.south) -- ([yshift=-4.5mm]sweep.south) -| (gov.north);
\node[font=\scriptsize, align=center, text width=2.9cm] at (study |- gov) {separate experiments\\ with settings or rules\\ fixed in advance};
\draw[arr, dashed] (sweep.north) to[bend right=35] node[above, font=\scriptsize] {development: sweeps may correct the rule} (rule.north);
\end{tikzpicture}
\Description{Flow diagram. Top row, left to right: issue study, liveness model, onset rule, scripted-model
reproduction and sweeps, with a dashed arrow from the sweeps back to the onset rule. From the sweeps, three arrows
lead to three parallel shaded boxes: prospective test, real model, and governor held-out test.}
\caption{Testing whether compaction prevents completion. Steps 1--4 derive a boundary from code and
calibration. Step 4 can revise the boundary after testing it (dashed arrow). Steps 5--7 separately test
predictions registered before execution, GPT-5-mini at fixed settings and a monitor on held-out cases.}
\label{fig:overview}
\end{figure}
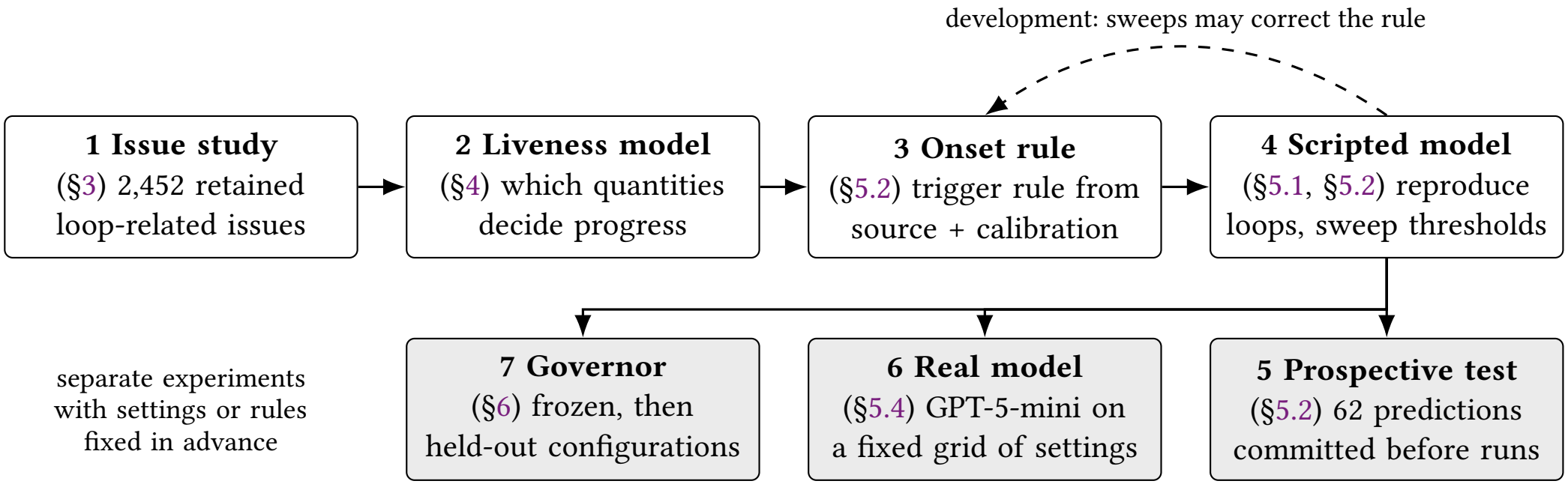

A model normally ends a run by replying without requesting a tool. The harness also has to manage
long conversations and failed requests. We examine how it does this in six open-source harnesses
(pi, Hermes, opencode, Codex CLI, OpenClaw and the OpenHands agent SDK).

\emph{Automatic compaction} depends on both a threshold and a measurement. The threshold can be an
absolute count, a fraction of the window or the window minus a reply reserve. The harness may estimate
size from characters, use the provider's token count or combine both. After compaction,
\emph{re-injection hooks} reload instructions, skills and memories. A \emph{continuation nudge} asks
the model to continue after compaction or an early reply.
\emph{Recovery} includes retrying failed requests, compacting and resending an oversized request,
and resuming a crashed session.

These mechanisms can undo each other's work. Reloading instructions consumes space just freed by
compaction. A nudge can restart a task after a final reply. Guards include retry caps, step limits,
checks that compaction freed space and detectors of identical consecutive calls.
A successful reply or tool call, a lower usage reading or a new turn may reset a guard to its full
budget. If the same event recurs on every cycle, the budget may never run out.
Figure~\ref{fig:overview} outlines how we test these interactions.

\begin{table}[t]
\caption{Terms used in this paper, with the section that defines them.}
\label{tab:terms}
\scriptsize
\begin{tabularx}{\linewidth}{@{}>{\raggedright\arraybackslash}p{0.27\linewidth}>{\raggedright\arraybackslash}X@{}}
\toprule
Term & Meaning \\
\midrule
Trigger; tail ($k$); floor ($p$) & Size above which the harness compacts; most recent steps kept verbatim, at most $k$ tokens; content present in every request (\S\ref{sec:defs}) \\
Working set ($W$\textsubscript{\textit{j}}, size $w$\textsubscript{\textit{j}}) & Content that must be in the context at the same time for a step to be done (\S\ref{sec:defs}) \\
Livelock; self-induced; bounded waste & Endless model calls with finitely many completed subgoals; self-induced: even under the cooperative model; bounded waste: a counter stops the run without progress (\S\ref{sec:defs}, \S\ref{sec:criteria}) \\
Onset ($\theta^\ast$) & Setting, predicted from source, separating scripted completions from failures (\S\ref{sec:onset}) \\
Feasible band; history band & Tail sizes that retain inputs and stay under the trigger; settings where fresh sessions finish but once-compacted ones stall (\S\ref{sec:feasibility}) \\
Ledger; joint load; frontier amnesia & Records of completed subgoals that a summary carries; ledger plus working set; loss of those records, so done work is redone (\S\ref{sec:defs}, \S\ref{sec:jointload}) \\
Certificate (C1--C5) & Five configuration conditions, each matching a failure mechanism (\S\ref{sec:certificate}) \\
Governor; epoch & Monitor limiting calls after apparent stalls; epoch: interval between compactions (\S\ref{sec:governor}) \\
\bottomrule
\end{tabularx}
\end{table}

\section{Empirical study}
\label{sec:study}

\textbf{RQ1} measures loop reports per issue and examines whether they persist after guard changes.
Language models screened reports, audited precision and coded mechanisms. We report agreement
between two model families.

\paragraph{Issue selection.}
We collected issues opened between 2025-01-01 and 2026-09-30 in the public trackers of 20 coding-agent harnesses
for six classes of loops involving harness operations. We searched for compaction, continuation (nudges, stop hooks, goal modes), retry, repeated
identical tool calls, recovery and resume, and re-injection. Class-specific queries returned 37{,}104 distinct issues
and a rule-based filter kept 6{,}011. A language-model agent screened for harness operations repeated without progress.
Written rules excluded incidental mentions, hypothetical cases, user resubmissions, repetition inside
one reply and loops in interfaces, transport or installation. The corpus holds 2{,}452
issues from 20 repositories (2{,}365 clusters after merging near-duplicates): 2{,}147 report an observed loop, 206
request a fix and 99 report a guard that fired wrongly.

A language-model agent read 60 issues in full, ten randomly chosen per class. Precision in this stratified
audit sample is 85.0\% under a broad criterion (a self-management loop is described, possibly with weak evidence)
and 61.7\% under a strict one (a harness mechanism is clearly the cause). It is highest for compaction (0.9 strict) and continuation (0.8) and lowest
for repeated calls (0.4), where many reports are channel-delivery repeats. We therefore treat retry, repeated-call and
recovery counts as upper bounds. Repeated identical calls form the largest class (1{,}110), followed by retry (727), compaction (476),
re-injection (263), continuation (223) and recovery (121); Appendix~\ref{s:study} gives repository counts and the full guard timeline.

\begin{figure}[t]
\centering
\includegraphics[width=0.82\linewidth]{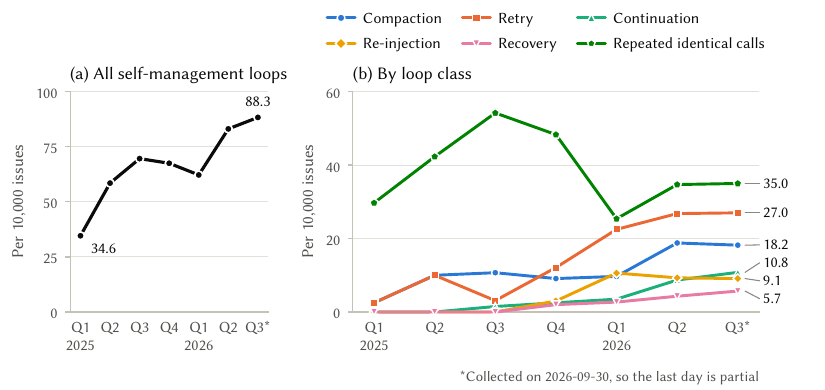}
\Description{Line charts of screened loop-related issues per 10,000 issues by quarter from 2025Q1 to 2026Q3, for
all classes together and for each loop class.}
\caption{Screened loop-related issues (all 2{,}452, including fix requests and guard misfires) per 10{,}000 issues
opened in the same repositories and quarter: (a) all classes, (b) by class. An issue can belong to several classes,
so the classes do not add up to the total.}
\label{fig:growth}
\end{figure}

Reports grew faster than issue volume (Figure~\ref{fig:growth}).
For each quarter we divide loop-related issues by all issues opened that quarter in the same repositories. The rate rose from 34.6 per 10{,}000 issues in 2025Q1 to 88.3 in 2026Q3, and from 34.6 to 77.4 when we count
only the 2{,}147 reports of observed loops. Two classes drove the increase. Compaction loops rose from 2.5 to 18.2
and retry loops from 2.5 to 27.0. Continuation, re-injection and recovery loops rose from zero. Repeated
identical calls fell from 54.2 in 2025Q3 to 35.0, during the rollout of detectors for
identical consecutive calls in most harnesses.

\paragraph{Attributing loops to mechanisms.}
Each coding sample holds ten random issues from each of the six classes, so that rare classes are represented. The
first coding axis is the condition that sustains the loop, one of the five checks of Table~\ref{tab:certificate}
with the first split in two. We ask whether the fixed content of every request (the \emph{floor})
exceeds the threshold or the next action's inputs (the \emph{working set}) fail to fit. Other causes
are summaries that fail to shrink, inaccurate size estimates, unbounded corrective actions and loss of
the list of completed subgoals (\emph{frontier amnesia}). Causes outside the checklist, such as repetition intrinsic to the model, are allowed. The
second axis records whether two or more harness mechanisms drive each other.

A Claude-family agent and a GPT-family model independently coded every sampled issue with a written codebook. After a first
sample of 60 issues we added two rules. The primary condition is the one whose repair alone stops
the loop. Repetition that no harness mechanism re-issues is intrinsic to the model.
On a fresh sample of 60, Cohen's agreement statistic on the first axis rose from $\kappa = 0.50$ to $\kappa = 0.72$ (78\%), and on the second it was $\kappa = 0.50$.

The Claude-family coder found enough detail to classify 53 issues and attributed 38 to a harness
condition (72\%). The GPT-family coder classified 48 and attributed 38 to the harness (79\%).
The overlap alone covers a majority of the full sample (\S\ref{sec:intro}).
Other causes included model repetition and concurrency bugs, mainly in repeated calls and re-injection.
Among the 47 issues on which the coders agree, the most frequent condition
is a corrective action re-issued without an effective bound (20), for example a failed compaction retried on every
turn because its failure counter is never checked. Misreading follows (8), for example a guard that re-checks with a
local token estimate while the trigger uses the provider's count; half of the sampled continuation loops are of this
kind. A floor above the threshold and frontier amnesia appear twice each. In 7 issues both coders find two or more
harness mechanisms driving each other. This axis counts only harness mechanisms, so the compaction--re-read
interaction of \S\ref{sec:testing} counts as one. Appendix~\ref{s:study} gives examples.

\paragraph{Reports after a guard change.}
From changelogs, releases and commits of five harnesses we identified guards added between May 2025 and
September 2026, such as circuit breakers after repeated compaction failures, caps on retries and stop-hook blocks,
de-duplication of re-injected instruction files, and detectors for repeated tool calls (Appendix~\ref{s:study}). For 46 guards
we compared equal periods of three weeks to 90 days on either side of the change date. Nine had no report of the targeted class
before the change and at least one afterwards. For the other 37, the rate per issue rose by more than 25\% for 14,
stayed between 0.8 and 1.25 times its earlier value for 16, and fell by more than 20\% for 7. In all, 13 of the 46
guards had a strictly lower rate afterwards. Usage and guard misfires can themselves affect these counts
(\S\ref{sec:threats}). Reports filed after the release of one thrashing detector quote its own message.

\noindent\textbf{Answer to RQ1.} Loop-related issues rose from 34.6 to 88.3 per 10{,}000 issues, and
all 46 changes with enough follow-up had subsequent reports of the targeted class.
These counts cannot tell us how many loops the guards prevented.

\section{Model}
\label{sec:model}

\textbf{RQ2} asks when even a cooperative model cannot finish. We first count the tokens needed
for the next action, then account for earlier work and finally ask whether a guard will stop a stall.
See Appendix~\ref{s:model} for sketches and Appendix~\ref{s:proofs} for proofs.

\subsection{Definitions and progress criteria}
\label{sec:defs}

\paragraph{Context and compaction.}
To find what can survive compaction, separate fixed text from replaceable history.
The \emph{context} $C$ is the sequence of messages sent to the model, of total size $|C|$ tokens.
The \emph{floor} of $p$ tokens appears in every request. It includes the system prompt, tool descriptions
and any instructions the harness reloads. A step is a reply or a tool call with its result.
Let $\theta$ be the size threshold and $g$ an upper bound on growth in one step. Before each agent call,
the harness compacts while $|C| > \theta-g$. In words, the trigger $\theta-g$ leaves space for the next step.

To determine which inputs survive, let $k$ be the tail budget in tokens. Compaction keeps the floor
and the longest suffix of whole steps that fits this budget. A summary replaces the rest of the history,
including any previous summary. Write $S^\ast$ for the size at which repeated summaries settle.
In words, an older file survives verbatim only if the tail reaches back to its read.

\paragraph{Tasks and inputs.}
To decide what counts as progress, we need to know which actions depend on others.
A task is a finite partial order $(\Pi,\le)$ of $n$ subgoals. Write $x\le y$ if $x$ is $y$ or must precede it.
For instance, a refactoring may require a new interface before any caller changes, but the callers can
change in any order. Subgoal $j$ needs a \emph{working set} $W_j$ of inputs totalling $w_j$ tokens,
including the calls that fetch them. In words, the model must see all these inputs at once, as when
reconciling two files verbatim.

\paragraph{Dependencies.}
The order tells us how much of the task a summary can leave implicit. The completed set $D$ is a
\emph{down-set}. With each subgoal $x$ it contains $\downarrow\!x$, meaning $x$ and all its predecessors.
Its \emph{frontier} $\max(D)$ consists of completed subgoals with no completed successor.
In words, listing the changed callers also tells us that the interface is ready.

To bound the longest such list, write $\mathrm{Inc}(j)$ for other subgoals independent of $j$ (neither
predecessors nor successors). A set of mutually independent subgoals is an \emph{antichain}.
The \emph{width} $\omega(X)$ of a set $X$ is the size of its largest antichain.
In words, a chain has width 1, while $n$ independent changes have width $n$.

\paragraph{Ledger.}
To remember progress across compactions, the summary carries a \emph{ledger} of pointers to finished
subgoals. Each pointer costs $\ell$ tokens. A lossless ledger for $D$ needs $\ell\cdot|\max(D)|$ tokens,
where the bars count frontier elements. A \emph{ledger-first} summariser keeps these pointers before
any narrative. In words, a chain needs only one pointer after work begins, but independent changes
each need their own.

\paragraph{Progress and livelock.}
To isolate failures caused by the harness, we rule out avoidable delays by the model.
The cooperative model chooses an unrecorded subgoal $j$ whose predecessors are recorded.
Ties are adversarial, allowing any eligible choice. It fetches missing inputs of $W_j$ one at a time
and records completion as soon as all are present. It never fabricates or quits early.

In words, the script always tries to finish its current subgoal.
To separate useful work from repeated effort, we count progress only when $D$ grows. In a \emph{livelock}, calls continue forever but $D$ grows only finitely
often. A livelock under the cooperative model is \emph{self-induced}. In \emph{bounded waste}, a counter
stops the stalled run. In words, once progress stops, the distinction is whether anything eventually ends the repetition.

\subsection{When the next step can finish}
\label{sec:feasibility}

A short tail can be harmless if the model can reload everything before the trigger fires.
We need to distinguish retention from recovery. Assume that the harness re-checks the trigger after
compaction, cuts at whole steps and has no other stopping rule. The floor, task message and summary
supply no working-set items. The model sticks to its chosen subgoal (Appendix~\ref{s:model}).

\begin{lemma}[Working-set feasibility]
\label{lem:feasibility}
Assume summaries of size $S^\ast$. While the cooperative model works on $j$, its new fetches form
the most recent steps. Compare two sizes, the tail budget and the space below the trigger.
\begin{enumerate}
  \item If $w_j \le k$ and $p + S^\ast + k + g \le \theta$, each compaction retains all inputs fetched
  during work on $j$, and $j$ completes.
  \item If $w_j > k$ and $p + S^\ast + w_j + g > \theta$, then once the session has compacted, no subsequent
  agent request holds all of $W_j$. An unfinished $j$ cannot complete.
  \item If $w_j > k$ and $p + S^\ast + w_j + g \le \theta$, at most one compaction during the work on $j$ finds
  more than $k$ tokens of new fetches for $j$. If it occurs, the tail holds only fetches for $j$ and no further
  compaction precedes completion. The model completes $j$ in either event.
\end{enumerate}
\end{lemma}

In words, case (1) keeps every new input. In case (2) assembling the files would itself cross the
trigger. In case (3) compaction may discard an input, but it also clears enough older history for
the model to recover the missing files.

\paragraph{A worked example.}
In the three-file pi run of \S\ref{sec:intro}, pi estimates the request at 25{,}303 tokens after the third
read. With 16{,}384 tokens reserved for a reply, the smallest window that avoids compaction before the write is therefore
$25{,}303 + 16{,}384 = 41{,}687$. At this window pi compacts once after the write and still finishes. At 40{,}000 tokens the window falls short. Whether the files survive now depends
on the tail. Unlike the lemma's whole-step rule, pi walks backwards and cuts when the accumulated size
\emph{reaches} the tail budget. It counts 24{,}079 tokens for the three files and their calls. Raising the budget
from 24{,}079 to 24{,}080 preserves all three and lets the run finish (Appendix~\ref{s:onset}).

The lemma adapts working-set reasoning~\cite{denning1968working} and the idea of fault-free
paging~\cite{rafique2026clawvm} to a harness. First, the lemma gives a \emph{feasible band} of tail sizes.
Under case (1), the tail must hold the inputs yet leave space for the floor and summary below the trigger.
Second, reloading instructions raises the floor and can push a task outside that band.

Third, a resumed session may fail where a fresh one succeeds. To see why, let $q$ be the task message
size and suppose $w_j>k$. A fresh session can assemble the files if $p+q+w_j+g\le\theta$.
A compacted session needs $p+S^\ast+w_j+g\le\theta$. In words, replacing a short task message with
a longer summary raises the required threshold. The gap is the \emph{history band}, of width
$S^\ast-q$ when $S^\ast>q$, as in pi and Codex (\S\ref{sec:history}).

\subsection{When completed work competes with the next step}
\label{sec:jointload}

A summary can grow precisely because the model makes progress. We need the largest ledger that
could accompany the inputs of $j$. At that point all predecessors are complete, unrelated subgoals
may be complete and no successor can be. Thus only immediate predecessors and unrelated subgoals
can be on the frontier. Call this set of candidates $X_j$. The \emph{joint load} adds the ledger size
to $w_j$. Let $\kappa$ be the largest such load and $s_0$ the fixed narrative size in each summary.

\begin{theorem}[Joint load]
\label{thm:jointload}
Keep the execution rules of \S\ref{sec:feasibility}, but let summary size vary with the ledger.
Assume a tail shorter than every working set and lossless ledger-first summaries. Each completion record costs at least $\ell$ tokens. Start immediately after compaction
with only the floor and a summary of size $s_0$, no completed work and an empty ledger. The largest frontier allowed by the dependencies for $j$ has size $\omega(X_j)$,
so define
\[
 X_j=\mathrm{Inc}(j)\cup\max(\downarrow\! j\setminus\{j\}),\qquad
 \kappa=\max_{j\in\Pi}\big[\,\ell\cdot\omega(X_j)+w_j\,\big].
\]
Every cooperative run from this start completes all subgoals if and only if
$p+s_0+g+\kappa\le\theta$. Computing $\kappa$ takes polynomial time.
\end{theorem}

In words, the inputs must fit alongside the longest list of completions possible when they are needed.
If the bound fails, some order stalls, possibly before reaching the maximising subgoal.
We stop at the last completed subgoal (M4 in Appendix~\ref{s:proofs}). Codex can still loop between its last
write and final reply (\S\ref{sec:repro}).

\paragraph{Example and proof idea.}
Let subgoal $a$ precede $b$, $c$ and $d$, which are mutually independent, and let
$e$ follow $b$. For $j = e$, $X_e = \mathrm{Inc}(e) \cup \{b\} = \{b, c, d\}$, an antichain of width 3. When $e$ is
attempted, $b$, $c$ and $d$ may all be done and the ledger holds three pointers ($a$ is implied). For $b$, $c$ and $d$
the width is 2. With equal working sets of size $w$, $\kappa = 3\ell + w$, attained at $e$.

For sufficiency, the frontier lies in $X_j$ and has size at most $\omega(X_j)$. The bound leaves
enough space to recover any missing inputs. For necessity, consider the worst order. Completing a maximum antichain of $X_j$ and its
predecessors leaves exactly that frontier and makes $j$ eligible unless the run has already stalled.
Bipartite matching computes such an antichain by Dilworth's
theorem~\cite{dilworth1950decomposition,fulkerson1956note}.

At fixed capacity this ledger cannot guarantee completion for tasks of unbounded width.
An external progress file removes the ledger cost if the environment identifies the next eligible step.
In pi, moving the list outside the summary let the script finish (\S\ref{sec:jointdyn}).

\paragraph{Lossy ledgers.}
Forgetting a pointer can force the model to redo work. To measure the delay we count \emph{epochs},
rounds of work separated by compactions. An interior round spans the interval between two compactions.
Let $c\ge 1$ be the integer number of subgoals the model can finish per epoch. At each compaction each pointer survives independently with probability $f$.
We compare the work possible per epoch with the expected loss from a full ledger (Appendix~\ref{s:model}).

\begin{proposition}[Lossy-ledger threshold]
\label{prop:lossy}
Start with an empty ledger for $n$ independent subgoals. Complete $c$ unrecorded subgoals per epoch
or finish if fewer remain. If $n(1-f)<c$, the expected number of epochs to finish is at most
$(n+c)/(c-n(1-f))$. If $n(1-f)>c$, it is at least $\exp((n(1-f)-c)^2/(2n(1-f)))$ under any execution order.
\end{proposition}

In words, when expected loss stays below capacity by a fixed fraction, forgetting costs at most a
constant factor in expectation. For fixed $c$ and $f<1$, expected time eventually grows exponentially
with $n$. The proof bounds the average decrease in remaining work and the chance of losing few enough
pointers to finish~\cite{chakarov2013probabilistic,janson1990poisson}.

\subsection{Guard resets and configuration checks}
\label{sec:certificate}
\label{sec:guards}

To decide if a stalled run must stop, we must track resets as well as attempts.
A \emph{reset graph} has finitely many control states. Each transition spends or restores the budgets
of specified guards. Assume the model can realise any path permitted by the budgets.
Termination for every model behaviour and every choice of bounds then has an exact test. Every
nonempty reachable closed walk must spend some budget that no transition on the walk restores
(Appendix~\ref{s:proofs}). In words, termination requires a guard that counts down across repetitions of each cycle.
This applies size-change termination~\cite{lee2001size} and the reset argument of Bounded
Loops~\cite{bhardwaj2026bounded}. In OpenClaw successful replies restored the recovery budget,
but a separate cap ended the run (\S\ref{sec:repro}).

Table~\ref{tab:certificate} collects the conditions into a \emph{liveness certificate}, a five-clause checklist.
Each clause targets a failure mechanism from the issue study.

\begin{table}[t]
\caption{Configuration checks for compacting harnesses. The middle column gives a possible symptom
of a failed check. Static checks inspect settings or code, and log checks use observed requests.}
\label{tab:certificate}
\footnotesize
\begin{tabular}{@{}>{\raggedright\arraybackslash}p{0.40\linewidth}>{\raggedright\arraybackslash}p{0.30\linewidth}>{\raggedright\arraybackslash}p{0.22\linewidth}@{}}
\toprule
Clause & Violation observed as & Check \\
\midrule
C1 Feasible load: $p + S^\ast + k + g \le \theta$ when the tail holds each working set (Lem.~\ref{lem:feasibility}), $p + s_0 + g + \kappa \le \theta$ when it is shorter than every one (Thm.~\ref{thm:jointload}) & floor above threshold; working set does not fit & static (config) + log \\
C2 Bounded summaries: $S^\ast$ bounded and counted in C1 & summaries grow across compactions & log \\
C3 Consistent sensing: trigger and check use calibrated estimates, with a margin between them larger than the estimator's error & compaction on stale or implausible usage & static + log \\
C4 Guards reset only on externally verified progress & retry and breaker counters reset every cycle & static (reset graph) \\
C5 Ledger preserved or externalised & completed work redone after compaction & log \\
\bottomrule
\end{tabular}
\end{table}

\subsection{Scope of the model}
\label{sec:assumptions}

The lemma tells us what to measure for one step. Each onset rule uses the harness's own trigger,
measurement point and tail accounting (\S\ref{sec:onset}). Appendix~\ref{s:model} details the differences.
Theorem~\ref{thm:jointload} and Proposition~\ref{prop:lossy} also need fixed dependencies and a pointer
ledger. Agents can discover subgoals as they work, and no tested harness implements this ledger exactly.
The lemma, onset rules and governor require no ledger.

Our script needs simultaneous verbatim inputs. Below the reference trigger in pi, 20 of 21 GPT-5-mini
successes never held all three documents in one request (\S\ref{sec:real}).
We read whole files. Paginated reads would give several units and remain untested. Truncation can
prevent a file from ever arriving, a different failure. Scripted summaries have fixed size and no
file content. Onsets depend on the default count of one token per four characters (\S\ref{sec:threats}).

\noindent\textbf{Answer to RQ2.} The predicted completion count matched all 23 scripted pi runs
with a lossless ledger. With random losses, simulation matched the completion or cutoff epoch in all
28 runs (\S\ref{sec:history}). Under Lemma~\ref{lem:feasibility}, once the session has compacted,
inputs too large for the tail cannot be assembled if they exceed the trigger together with the floor
and summary, even when the excess comes entirely from records of earlier progress.

\section{Reproduction and prediction}
\label{sec:testing}

\textbf{RQ3} tests predictions from harness code on new scripted tasks.
We also test whether real models enter the same cycle when free to choose a reading strategy.

\paragraph{Scripted cooperative model.}
A deterministic server replaces the model. It supports the three APIs used by the harnesses
(Anthropic Messages, OpenAI Chat Completions and OpenAI Responses). Each task specifies fixed-size
files with start and end markers. Both markers must appear in a request for a file to count as present.
The server asks the harness's read or shell tool for the first missing file. Once all are present, it
requests a write. It can issue its final reply when it sees the write record.
Summaries have fixed size and no file content. The server reports one token per four characters by
default. An optional hard limit simulates the provider's context-length error.

\paragraph{Harness setup and outcomes.}
Each harness in Table~\ref{tab:repro} ran one task non-interactively in a Linux container on macOS
(Appendix~\ref{s:repro}). We directed its provider requests to our single-process server.
We varied documented settings (window, threshold, reserve and tail) around the predicted boundary.
Normal completion requires both a result file and a successful exit. Runs end on exit, at a request
or step cap, or at a time limit of 30 to 360\,s where we set one.

\paragraph{Observable criteria.}
\label{sec:criteria}
A finite test cannot observe an infinite run. We use the request log to distinguish who stopped
the run and why (Appendix~\ref{s:real}). A scripted run counts as a \emph{livelock} when our timer or request cap
stops it after at least three compactions, once requests have become periodic. It counts as
\emph{bounded waste} when a harness limit on steps, attempts or calls stops it without a result after
at least three compactions.

For real models (\S\ref{sec:real}), we count a livelock when a test limit stops a run after at least
three epochs and the last three brought no new information, or after nine consecutive summarisation
requests. For threshold sweeps, failure to complete normally includes detector stops, retry limits,
success without a result and loops after writing. We exclude 11 of the 549 runs from
Figure~\ref{fig:onset} because they fit no class.

\paragraph{Use of AI tools.}
Language-model agents also compiled the guard timeline and wrote container definitions, drivers,
the scripted model and analysis scripts. They ran the sweeps, derived trigger rules and onset formulas
from code and assisted with the literature search and writing. We compiled some source mappings and
explanations manually.

\subsection{Reproducing the loops}
\label{sec:repro}

We reproduced loops in every tested release (Table~\ref{tab:repro}). Four harnesses looped until
our timers expired at the settings and entry points shown. OpenHands reached its step limit and
OpenClaw its overall limit on attempts. Appendix~\ref{s:repro} traces each cycle to code.

\begin{table}[t]
\caption{Scripted reproductions. Livelocks reached our time limit. Bounded waste ended at a harness
limit. The server counted compactions, reads (repeats in parentheses), writes and prompt tokens.
Token totals exclude ten OpenHands judge requests carrying the entire history (up to 22.7 million tokens).
At larger windows (200k, Hermes 400k, Codex 65k) each harness finished with no compaction and one
write, using 78 thousand to 790 thousand prompt tokens.
\textsuperscript{a}No agent action after the first compaction.}
\label{tab:repro}
\scriptsize
\setlength{\tabcolsep}{3pt}
\begin{tabularx}{\linewidth}{@{}l>{\raggedright\arraybackslash}Xrrrr>{\raggedright\arraybackslash}p{0.2\linewidth}@{}}
\toprule
Harness & Configuration & Compact. & Reads (rep.) & Writes & Prompt tokens & Outcome \\
\midrule
pi 0.99.1 & window 40k, 180\,s & 2{,}731 & 2{,}733 (2{,}730) & 0 & 51{,}982{,}256 & livelock \\
Hermes bddd22be & context 64k, one-shot, 240\,s & 716 & 3{,}583 (3{,}577) & 0 & 132{,}051{,}919 & livelock \\
Hermes, library call & context 64k, cron platform & 5 & 27 (21) & 0 & 936{,}188 & guardrail stop, reported completed \\
OpenHands SDK 1.50.0 & window 16{,}384 (minimum) & 498 & 2 (0) & 0 & 346{,}443 & bounded waste (500 steps)\textsuperscript{a} \\
OpenHands SDK & window 25k, goal mode & 1{,}249 & 3{,}751 & 0 & 77{,}014{,}970 & bounded waste ($10 \times 500$ steps) \\
opencode 1.18.33 & window 8k, text reply, 180\,s & 1{,}134 & -- & -- & 9{,}599{,}917 & livelock \\
opencode & window 30k, hard limit, 180\,s & 330 & 993 & 0 & 27{,}673{,}436 & livelock (overflow) \\
Codex CLI 0.159.2 & compaction limit 4{,}000, 180\,s & 1{,}269 & 1{,}269 (1{,}268) & 0 & 29{,}259{,}621 & livelock \\
OpenClaw 2026.9.7 & window 40k, hard limit & 32 & 262 (249) & 0 & 9{,}283{,}619 & bounded waste (32 attempts), reported timeout \\
OpenClaw & as above, counter reset removed & 3 & 38 (25) & 0 & 1{,}250{,}149 & stops after 3 compactions \\
\bottomrule
\end{tabularx}
\end{table}

In \textbf{pi} the largest request reaches just 17{,}681 tokens (44\% of the window), although all three files
would fit in 25{,}322 tokens. In \textbf{Hermes} the first reply resets the attempt counter in 645 of 645 cycles
of a library run. Every compaction lowers usage to 37--40\% of the threshold. The chat command stops at 500
iterations, the one-shot command runs until our limit, and the unattended guardrail reports completion without a result.

In \textbf{OpenHands} the pinned prefix plus summary exceeds the smallest window. The compaction routine counts events, so it keeps compacting without another agent action. At 25k its detector misses a period-three cycle.
\textbf{opencode} adds a continuation message even when it compacts a final text reply. At zero usable
space this happens 1{,}134 times. \textbf{Codex CLI} drops tool outputs during compaction. In a band
about 95 tokens wide below the onset, 35 of 37 runs write the result but lose the record and fail to exit before
our limit. In \textbf{OpenClaw} all 32 overflows count as attempt 1 of 3 because a successful reply resets the
counter. Removing the reset ends recovery after three compactions.

\paragraph{Root causes.}
Two patterns recur (Table~\ref{tab:rootcause}). No tested harness compares the floor and the working set with its threshold
before it compacts, so each can be configured into a violation of C1. Local checks are absent, reset by the cycle itself or blind to task progress.

\begin{table}[t]
\caption{Why local checks failed in each tested release. Source locations identify the checks
or missing bounds. Clause identifiers refer to the configuration checks in Table~\ref{tab:certificate}.
Appendix~\ref{s:repro} gives the corresponding cycles.}
\label{tab:rootcause}
\footnotesize
\def\UrlBreaks{\do\/\do\.\do\-\do\_\do\:\do\,}\def\UrlFont{\ttfamily\scriptsize}
\setlength{\tabcolsep}{3pt}
\begin{tabularx}{\linewidth}{@{}l>{\raggedright\arraybackslash}Xl>{\raggedright\arraybackslash}p{0.4\linewidth}@{}}
\toprule
Harness & What defeats the bound & Clauses & Source \\
\midrule
pi & no compaction count; repeat check disarmed by the next read & C1, C4 & \path{agent-session.ts:735-745}, \path{compaction.ts:876-878} \\
Hermes & attempt counter reset by the next response; breaker sees only shrinkage & C1, C4 & \path{turn_usage.py:140-155}, \path{context_compressor.py:2795-2827} \\
opencode & ``Continue'' message defeats the exit; no count, no step limit & C1, C3, C4 & \path{prompt.ts:1319-1328}, \path{overflow.ts:10-20} \\
Codex CLI & counter never compared with a limit; record of writes dropped & C1, C5 & \path{session/turn.rs:599-644}, \path{compact.rs:245-400} \\
OpenHands & progress counted in events; only the step limit holds & C1, C2 & \path{llm_summarizing_condenser.py:155-167, 430-434} \\
OpenClaw & recovery cap reset by the first successful reply & C1, C3, C4 & \path{context-recovery-state.ts:29-32}, \path{overflow-context-recovery.ts:250-377} \\
\bottomrule
\end{tabularx}
\end{table}

\subsection{Predicting the onset from source}
\label{sec:onset}

The \emph{onset} $\theta^\ast$ separates scripted failures from normal completions.
We report the smallest completing window or limit, except in opencode where the rule gives the last
failing setting. Lemma~\ref{lem:feasibility} identifies what to measure. The source determines when
the harness measures it. A calibration run far from the boundary supplies sizes such as the floor.

In \textbf{pi}, let $R$ be the reply reserve and $E$ the estimate after the last read returns.
The predicted boundary is $\theta^\ast=R+E$ (\S\ref{sec:feasibility}). Below it the script loops if
the working set reaches or exceeds the tail budget by pi's count. In \textbf{opencode} the decisive
measurement comes earlier. Let $U$ be usable input and $c_{\mathrm{last}}$ the reported usage of
the step requesting the last file. That usage excludes the file itself. The script loops for $U\le c_{\mathrm{last}}$. Appendix~\ref{s:onset} gives details of the five rules beyond pi.

\paragraph{Prospective test.}
For each harness we chose a file count or size absent from development. Calibration runs at least
15\% from the onset supplied missing sizes. Before executing any scored point, we committed the six
rules and all 62 predictions. We tested ten settings per harness (twelve for OpenHands), including
the adjacent integers straddling the boundary. We ran each point once and kept predictions unchanged.

All 50 runs of pi, Hermes, opencode, OpenClaw and Codex matched. In these five series the predictions
located the boundary to the token in the calibration environment. The OpenHands per-token model
matched 10 of 12 runs. Its two misses, 1 and 5 tokens below the onset, are consistent with the variation
observed in ten diagnostic replicates after scoring.

\begin{figure}[t]
\centering
\includegraphics[width=0.82\linewidth]{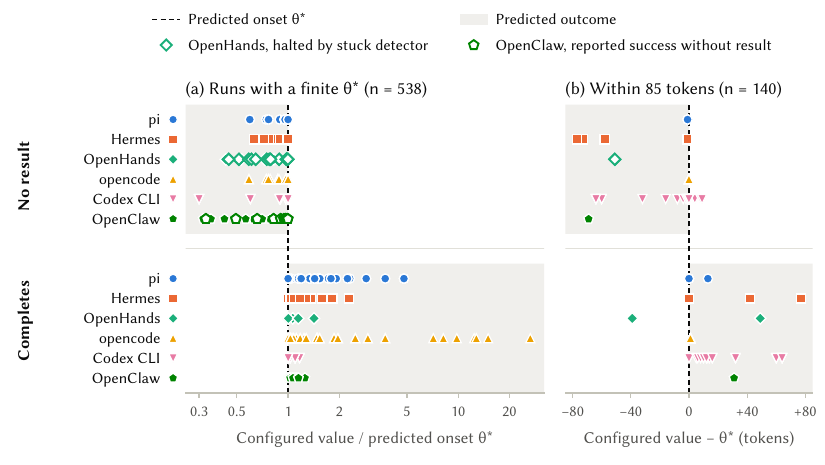}
\Description{Two scatter panels of threshold runs, one point per run, with the configured value relative to the
predicted onset on the horizontal axis and the outcome, completed or not completed normally, marked per run; shading
marks the predicted outcome.}
\caption{Scripted development sweeps in six harnesses. Shading predicts completion or failure
at each setting. A run labelled \emph{no result} lacks a result file or a successful exit.
Panel (a) divides the setting by the predicted boundary $\theta^\ast$ for all 538 classified runs with
a finite boundary. Panel (b) shows the 140 runs within 85 tokens of $\theta^\ast$. Predictions match
526 runs. The piecewise OpenHands rule misses two runs that its per-token model places correctly.
The ten Codex misses lie at or just above boundaries registered 5 and 10 tokens too low.}
\label{fig:onset}
\end{figure}

\paragraph{Development sweeps.}
Of 538 classified runs, 526 matched (Figure~\ref{fig:onset}). Appendix~\ref{s:onset} explains the denominators,
including eight additional OpenClaw runs that stopped immediately and an OpenHands per-token
model that places all 68 runs. We revised three rules during development. The initial OpenClaw
rule overshot the onset. We finished the OpenHands model partway through its sweep and added two
missing quantities to the Codex rule afterwards. We score Codex against its registered predictions.

\subsection{Effects of session history and completed work}
\label{sec:history}
\label{sec:jointdyn}

A single compaction can turn a successful task into a persistent loop at the same setting.
This dependence on history is characteristic of metastable failures~\cite{bronson2021metastable,huang2022metastable}.
Appendix~\ref{s:history} gives the series.

\paragraph{History band.}
In pi a fresh session completes from 41{,}687 tokens up. After one compaction a resumed session still
loops at 42{,}082. In Codex one forced compaction shifts the boundary from 32{,}879 to 33{,}394 with a
400-token summary and to 36{,}994 with a 4{,}000-token summary. The shift tracks summary size.

\paragraph{Joint load.}
In pi the script tracks twenty subgoals using the ledger of \S\ref{sec:model}.
Each needs two files of 3{,}000 tokens. The summary reserves $\ell=400$ tokens per pointer and
the tail holds less than one working set. As a chain, all twenty complete. As an antichain, eight complete and the run then livelocks on
the ninth (776 compactions in 60\,s). A ledger in a progress file, or an order of width four, lets all twenty finish.
We included pi's summary metadata in $s_0$ and $\ell$. Predictions fixed before varying $\ell$ and the
window matched every run. Here each new subgoal starts
with a compacted ledger, so the load bound applies directly despite the short completion writes (Appendix~\ref{app:joint}).

\paragraph{Lossy ledgers.}
Forgetting slowed the script sharply as width grew. At retention probability 0.7 and three
completions per epoch (critical width 10), antichains of size 6 to 12 finished within 23 epochs.
One of size 14 took 73 to 152 epochs. None of four runs with 18 finished within 400.
This is consistent with Proposition~\ref{prop:lossy}. Before execution we simulated pi using
the scripted summariser's seeds and draw order. The simulation matched every completion or
cutoff epoch.

\subsection{Tests with real models}
\label{sec:real}

GPT-5-mini entered the cycle even when free to choose what to read. Below a reference setting
from scripted calibration, 11 of 40 runs looped in pi, 2 of 40 in opencode and none of 40 in Hermes.
Above it, no run looped in any of the three harnesses (0 of 120).

\paragraph{Task and configuration.}
We chose a comparison task to control the input size while leaving the reading strategy open.
Each account lists the same storage lots in its own wording and swaps the counts of one pair. Comparing accounts
reveals the swaps. Paraphrases defeat text search, and swapping preserves the multiset of counts.
The script needs all accounts in full at once. A real model can extract and compare counts. Each account has
about 8{,}000 tokens. We use three accounts in pi and opencode and ten in Hermes, which refuses context lengths
below 64{,}000. The task mentions neither reading strategy nor notes. After a pilot (a preliminary trial) we cut each account from
about 59 to 30 lots at the same size and accepted correct final messages as well as answer files (Appendix~\ref{s:real}).

We chose GPT-5-mini for its cost and 400k-token window. On 30 September 2026 OpenRouter listed prices of
\$0.25 per million input tokens, \$0.025 per million cached input tokens and \$2.00 per million output tokens.
Every trigger lay below the provider's window, so the harness configuration alone set the compaction threshold.

On that date pi 0.99.1, opencode 1.18.33 and Hermes bddd22be called \texttt{openai/gpt-5-mini} through
OpenRouter. Responses named no dated snapshot. We set no temperature, top-p or seed. The opencode and
Hermes clients requested reasoning effort ``medium'', pi none. Omitted parameters took provider defaults.
The harnesses ran unmodified in Docker behind a metering proxy and the governor of \S\ref{sec:governor}
in observe-only mode (Appendix~\ref{s:real} gives images and limits).

We retained the original scripted calibration values $\theta_{\mathrm{ref}}$ after adjusting the task
(Appendix~\ref{s:real} reports the shifts). At a fixed 65{,}536-token window we varied pi's trigger via its reply reserve
and opencode's usable input via its input reserve. In pi, $\theta_{\mathrm{ref}}$ was the estimate after the last read
(26{,}680 tokens). Just below it the script could still finish after one compaction and a re-read. In opencode
the reference was the first completing setting (24{,}015), one token above the scripted onset of \S\ref{sec:onset}.
In Hermes we varied context length (reference 137{,}514). We ran the same 20 tasks (seeds 1 to 20) at 0.5, 0.8,
1.25 and 2 times $\theta_{\mathrm{ref}}$. Seeds fix the tasks. Model sampling remains free. We use one-sided exact
permutation tests that compare settings within each seed. A watchdog stops runs after eight epochs without new information or 60 requests.
Token, cost and time limits also apply. Of 13 main-grid livelocks, 12 hit the epoch limit and one the request limit.
Success requires correct answers for all accounts.

\paragraph{Results.}
In pi, 39 of 40 runs above the reference succeed. Of these, 38 hold all three accounts in one
request. No run spends more than two epochs without new information. Below the reference, 21 of 40
succeed and 20 of these never hold the three accounts together. The 11 livelocks repeat reads
with a compaction every one to three actions and no write (success and livelock differences both
$p<0.001$).

In Hermes, with ten accounts, 39 of 40 runs below the reference compact. None succeeds (25 give
no answer and 15 a wrong one). Above it, 36 of 40 never compact and 23 succeed ($p<10^{-8}$).
In opencode GPT-5-mini keeps working after its last read. Every run up to $1.25\,\theta_{\mathrm{ref}}$
therefore compacts before answering. Runs without compaction succeed in 13 of 14 cases, compared
with 35 of 66 with compaction ($p=0.02$).

In a separate check at zero usable input all three opencode runs livelocked. We tested a second model
in Codex CLI 0.159.2. With a declared window of 8{,}000 tokens, below the floor, GPT-6-luna livelocked
in both runs. With a 272k window and a compaction limit of 4{,}000 tokens it compacted after every
tool step yet finished all three runs.

\noindent\textbf{Answer to RQ3.} Predictions registered before testing matched 60 of 62 outcomes
on released harnesses. Source and calibration located the scripted boundary to the exact integer
in five of six prospective series. In the separate GPT-5-mini experiment, all 13 main-grid
livelocks occurred at settings below $\theta_{\mathrm{ref}}$.

\section{Governor}
\label{sec:governor}

\textbf{RQ4} tests whether an external monitor can interrupt a loop without disrupting useful work.
Our governor sits between harness and model. It estimates progress from tool activity (C4) and
reports evidence of missing inputs (C1) or lost completion records (C5) in all three request formats.

\paragraph{Measuring progress.}
For each session the governor counts compaction epochs since the last \emph{external} progress event. A tool result
must pass two tests. The call identifier must be new. Previously unseen lines must contribute at
least 64 characters and at least 10\% of the text after trimming whitespace and dropping empty lines. A new write call counts if its combination of tool name and arguments is new to the session.
Repeating the same write has no effect. A new write counts even if it fails. Completing a reply or a compaction never resets the counter (clause C4).

\paragraph{Epochs and escalation.}
The governor groups successive summarisation requests into one epoch. It recognises these by a summary
instruction in a request without tools. Other tool-less requests are auxiliary and always pass through.
A sharp drop in request size marks a compaction without a model call. With patience $K$, the first agent
request after $K$ epochs without progress or the $3K$-th summarisation request without an intervening agent
turn triggers escalation. The governor answers that and later non-auxiliary requests locally with a diagnosis
in a final message (soft mode) or a non-retryable error (hard mode).

We bound what reaches the model after visible progress stops (Appendix~\ref{s:proofs}).

\begin{proposition}[Bounded waste]
For any model and a harness whose compactions the governor recognises, after the last observed progress event
the governor forwards agent requests for at most $K$ epochs and at most $3K-1$ consecutive summarisation requests
between agent turns. The bound allows arbitrarily many agent requests within an epoch.
\end{proposition}

In words, the two limits cover repeated compactions and repeated requests for summaries.
A harness can keep calling the proxy after escalation. We next specify when the proxy stays silent.

\begin{proposition}[No interference with progress]
If every agent request of a session arrives less than $K$ epochs after the latest progress
event (including any in that request, counting from session start if none) and no $3K$ summarisation requests arrive without an agent turn between them, the governor forwards every request
with its body unchanged.
\end{proposition}

In words, a session stays uninterrupted if it shows progress often enough and avoids long bursts
of summaries. For $K\ge 2$, a new write in every $K-1$ consecutive epochs suffices for the first condition.

\subsection{Interventions and premature stops}
Across both modes the frozen governor stopped all 48 held-out scripted loops and spared all 48
controls. It forwarded 86.8\% to 99.8\% fewer tokens on loops than unguarded runs with the same
time limit.

We set $K=3$ before the first run. Development used 15 reproduced loops and 18 control configurations
(11 completing without compaction and 7 with compaction), each run twice per mode.
We then froze the governor and recorded expected outcomes for 24 held-out configurations,
two new loops and two new controls per harness.

\paragraph{Development runs.}
The governor intervened in all 60 loop runs. It forwarded 86.7\% to 99.8\% fewer prompt tokens,
including 735 thousand instead of 132 million in Hermes. All 30 hard-mode and 26 of 30 soft-mode runs
ended. In the other four, opencode had zero usable input. It compacted after the governor's answer
and kept calling. Only seven requests reached the model. The governor's diagnosis names a violated clause in every loop, most often a working
set that does not fit above the floor (nine loops).

The governor spared the 44 non-compacting control runs and
24 of the 28 that compact and complete. The exceptions are four runs of a pi session at the upper edge of the history
band (\S\ref{sec:history}), whose five compactions bring no new information. With $K = 4$ this session completes and
all 16 loop runs still trigger intervention (Appendix~\ref{s:governor}).

\paragraph{Interventions with GPT-5-mini.}
We tested hard mode on the task of \S\ref{sec:real} with $K=3$, seeds 1 to 10 and settings
$0.8\,\theta_{\mathrm{ref}}$ and $1.25\,\theta_{\mathrm{ref}}$. Below the reference in pi the governor stopped
all ten runs after four to seven epochs. It diagnosed insufficient space for the inputs and forwarded
32\% of the prompt tokens used in separate unguarded runs. On the same ten inputs those runs yielded
six successes, one livelock, two other limit stops and one wrong answer. The seed fixes the task alone.
Because the model samples fresh replies, we cannot tell which interrupted runs would have succeeded.

Below the reference the governor never intervened in opencode or Hermes. Above it, the only
interventions were in two opencode runs that kept reading after writing the correct answer.
A soft stop looks like success in all six harnesses' own status, while a hard stop reaches the user in four.

\noindent\textbf{Answer to RQ4.} The governor stopped all 48 held-out scripted loops and spared all
48 controls, but its four premature stops in development show why a lack of visible progress alone
cannot establish that a run will never finish.

\section{Discussion}
\label{sec:discussion}

\subsection{Implications for harness developers}
\label{sec:implications}

\emph{Before a run}, reject settings where the floor alone reaches the trigger, including zero usable space
(C1, Table~\ref{tab:certificate}). If feasible, choose a tail large enough to hold the next working set while
leaving room for the floor and summary (C1, C2). Test a resumed session too. In pi and Codex the summary
takes more room than the original task message (\S\ref{sec:history}).

\emph{During a run}, use the same calibrated measure to trigger compaction and verify its effect (C3).
Reset counters only on evidence of progress (C4). Removing the reset on a successful reply stopped OpenClaw
after three compactions. Store completed work outside the summary (C5). A progress file let all twenty
subgoals finish where the summary alone stalled after eight (\S\ref{sec:jointdyn}). Verify the result
independently of exit status. Hermes and OpenClaw can report success without a result. A soft governor stop can also look like success.

\subsection{Threats to validity}
\label{sec:threats}

\paragraph{Construct validity.}
Our scripted model requires verbatim inputs, repeats identical read calls, never writes partial results
and never fabricates. A real model can escape by taking notes or guessing, and agents missing a fact
often fabricate an answer~\cite{mohammadi2026working}. Scripted failures establish that a configuration
can trap a cooperative model. Section~\ref{sec:real} measures how often GPT-5-mini enters the cycle on a controlled task. Section~\ref{sec:assumptions} explains how fixed subgoals and working sets limit the analysis.

\paragraph{Internal validity.}
Absolute onsets depend on the scripted token count (by default one token per four characters). We revised
three rules during development, including one revision to the OpenClaw formula
(\S\ref{sec:onset}). We committed the prospective predictions before scoring and tested each point
once. Exact boundaries can depend on the environment.
Hermes includes the date in its system prompt. Rerunning on another date shifted a previous onset by two tokens. We therefore ran
the registered Hermes series and calibration on the same date.

Our record places the GPT-5-mini reference settings before the pilot but lacks an independent
timestamp. The pilot led to changes in task difficulty and scoring (\S\ref{sec:real}).
During development we revised the governor four times (request classification, epoch counting,
novelty and diagnosis). We fixed $K=3$ before the first main run and tested the frozen governor
on held-out settings (\S\ref{sec:governor}). Separate
sensitivity checks used $K = 4$ with the final governor and $K = 5$ on two pi configurations with an earlier version.
Time limits of 30 to 360 seconds and step caps censor long runs (\S\ref{sec:criteria}).
Hundreds of repeated cycles and inspection of code for effective bounds support persistence.

\paragraph{External validity.}
We tested six harnesses on two scripted task shapes (one working set and a sequence of subgoals).
Other workloads may reach other controllers. Section~\ref{sec:real} tests closed-weight GPT-5-mini on a synthetic
task with known inputs and a second model in Codex CLI. These runs cannot estimate loop rates on repository
tasks, where agents discover which files matter.

Keyword searches limited the corpus to English issues. Language-model agents screened, audited and coded
issues. The audit gives each class equal weight (ten issues each). After one codebook revision the
two model families agreed with $\kappa = 0.72$ on the primary condition. On the cross-controller axis
($\kappa = 0.50$) we count only issues both coders agree on.

\paragraph{Conclusion validity.}
Guard comparisons are observational. Reporting volume and the user population change over time,
and guard misfires can themselves generate reports.
The evidence supports checking whether a particular configuration admits a cycle. Estimating how often
users encounter it would require data on workloads and exposure to that configuration.

\section{Related work}
\label{sec:related}

\paragraph{Failures of coding agents and their harnesses.}
We hold the model policy fixed to reproduce one class of failure in which a harness operation
repeats without progress. Empirical studies catalogue bugs in coding tools~\cite{zhang2026engineering},
at the model--harness boundary~\cite{chen2026understanding}, in agent software and
frameworks~\cite{zhu2026agent,zhang2026understanding,rahardja2025agents} and in multi-agent
systems~\cite{cemri2025multi}. Others attribute failures in traces~\cite{deshpande2025trail,zhang2025agent}.
Islam et al.~\cite{islam2026agents} classify 1{,}268 bug-related posts and code snippets by type,
root cause and component. Ehsani et al.~\cite{ehsani2026coding} explain why agent-authored pull
requests go unmerged. Hasan and Biswas~\cite{hasan2026breaks} derive a taxonomy of operational
safety failures from 185 studies and 547 incidents.

Of the 21 issues that the study of 3{,}864 bugs~\cite{zhang2026engineering} shares with our
corpus, 5 carry its root cause of infinite loops or recursion, and none of its top-level categories is this class.

Ben Sghaier et al.~\cite{bensghaier2026blame} also hold the model fixed and show across 35 releases of one harness
that harness updates change agent quality on SWE-bench Verified. They trace changes to architectural decisions. We predict from source
where one specific loop begins under a scripted policy. Other studies compare
compaction and retry designs~\cite{rombaut2026scaffold,barbaste2026harness,liu2026dive} or count compactions in
traces~\cite{liu2026agentic,zhu2026tracelab}.

\paragraph{Testing agents and detecting loops.}
AgentInspect~\cite{manke2026agentinspect} generates coverage-guided tests for LangChain agents, simulates abnormal tool
responses and detects six categories of behavioural failure in trajectories. We script cooperative model replies to isolate the effect of harness settings. George et
al.~\cite{george2026unsupervised} use trajectory structure and semantics to detect futile cycles without supervision.
Other work flags anomalous traces or repeated calls~\cite{dubey2026real,bui2026building}, stops runs predicted to
fail~\cite{sadhuka2025evaluator} or restarts failing runs~\cite{wang2026fail}. Since agents assess their own
progress unreliably~\cite{park2026agent,wang2026unreliable}, our governor counts compactions between external
signs of progress, and its diagnosis identifies a suspected configuration fault.

\paragraph{Bounds and run-time enforcement.}
IAL-Scan~\cite{hou2026agents} finds feedback paths without an effective bound in agent applications but excludes
framework implementations and semantic non-progress. Bounded Loops~\cite{bhardwaj2026bounded}
shows how repair edges that restore per-node budgets can defeat termination.
We apply that argument and size-change termination~\cite{lee2001size} to guards in six released
harnesses. In OpenClaw we isolated the reset to a successful reply and removed it. The local
recovery cap then stopped the cycle (\S\ref{sec:repro}).

Agent runtimes have been verified for safety
and resumption~\cite{khan2026stop,khan2026verified,khan2026resume}. Agent protocols are checked with temporal
logic~\cite{xia2026tracefix,nikolaou2026camelot,allegrini2025formalizing}, and run-time enforcement constrains
actions~\cite{wang2026agentspec,chen2025shieldagent,miculicich2025veriguard,ray2026enforced}. ProbGuard~\cite{wang2026probguard}
predicts safety violations from a Markov chain learned over abstract agent states. Our governor bounds compaction epochs without observed progress. Liveness has also been proved for cluster
controllers~\cite{sun2024anvil}.

\paragraph{Context management and memory hierarchies.}
Compaction designs let agents compact themselves~\cite{li2026self}, validate summaries~\cite{chen2026slipstream},
structure eviction~\cite{semenov2026compaction}, keep discarded content addressable~\cite{dang2026addressable} or
lossless~\cite{ehrlich2026lcm}, or save cost~\cite{nguyen2026cliffcompaction,cim2026parallel,xu2026tokenpilot,song2026cache,lumer2026break,khailo2026keeping}.
Empirical studies measure what compaction
loses~\cite{liu2026context,wang2026lost,chen2026governance,saha2026delivery,min2026reliable,mohammadi2026working,mehrotra2026dude}.
Compaction theory~\cite{tirmazi2026context} bounds a single compaction and leaves repeated compaction open.

Denning's working-set model relates page demand to available
memory~\cite{denning1968working,denning1970virtual,denning1980working}. In our setting compaction
itself creates the next demand by removing a file. Even when the files fit in the window, the
trigger can prevent the model from ever using them together.

Following MemGPT~\cite{packer2023memgpt}, Pichay~\cite{mason2026missing} explains eviction and
refetching in paged contexts. Other systems learn paging policies~\cite{chen2026neural}.
ClawVM~\cite{rafique2026clawvm} rules out faults when the required content fits at minimum fidelity.
We distinguish an eviction the script can recover from (Lemma~\ref{lem:feasibility}, case (3))
from an eviction that prevents completion. The comparison includes space for records of finished work.
We used release-specific measurements to register predictions before testing unseen file counts
and sizes (\S\ref{sec:onset}).

\paragraph{Livelock and metastability in systems.}
Receive livelock~\cite{mogul1997eliminating}, the domino effect of uncoordinated
checkpoints~\cite{randell1975system,elnozahy2002survey}, and metastable
failures~\cite{bronson2021metastable,huang2022metastable,isaacs2025analyzing,majumdar2026learning} all involve a mechanism that sustains the failure it was meant to manage. In pi and Codex we trace the difference between fresh and resumed sessions to the size of
the summary that replaces the task message.

\section{Conclusion}
\label{sec:conclusion}

Compaction can repeatedly remove a needed input even when every file fits in the model's window.
Source code and calibration let us predict where this prevents a scripted model from finishing.
The governor stopped every held-out scripted loop and spared every control. With GPT-5-mini,
slow progress and a genuine loop can look alike to the monitor.

Future work should measure how locally served open-weight models escape by guessing or taking notes, trace
working sets during bug fixing and refactoring, and extend the joint-load theorem to newly discovered subgoals.
A monitor inside the harness could use counter resets to distinguish slow progress from a loop. In the meantime,
leave room below the trigger for the next step and reset guards only on progress the environment can verify.

\paragraph{Data availability.}
A curated replication package is being prepared for public release and is available from the authors on request. It includes issue identifiers and
links, screening and coding labels, audit results, the scripted model, experiment drivers and container definitions,
the governor, registered predictions, selected run records, analysis scripts, and supplementary proofs. The scripts
reproduce the principal quantitative results and figures from the included records. The source-code mappings in
Table~\ref{tab:rootcause} were compiled manually. Issue bodies, comments, complete model transcripts, and some
diagnostic logs are omitted. Repeating the screening or inspecting the original reports requires retrieving the
linked issues. Repeating the real-model experiments requires access to the corresponding model services.


\clearpage
\appendix
\section{Proof sketches and model assumptions (\S\ref{sec:model})}
\label{s:model}

\paragraph{Summary sizes.}
At the next compaction the summary is itself
summarised. We write $\phi$ for the map from the size of one summary to the size of the next, so the sizes follow
$s_{i+1} = \phi(s_i)$; for a nondecreasing bounded $\phi$ on integer token sizes they converge to a fixed point $S^\ast$, the size at which
summaries settle. A summariser that always returns a summary of the same size has $S^\ast$ equal to that size.

\paragraph{Two liveness properties.}
Classical livelock is the special case of two processes whose reactions to each
other keep both busy; here the two are the compactor and the model. We distinguish two liveness properties, one
demanding robustness against any model and one demanding only that a well-behaved model succeed:
\begin{itemize}
  \item \textbf{P1 (adversarial model).} Under weak fairness of replies only (every request is eventually
  answered), the run eventually makes progress or escalates to a human.
  \item \textbf{P2 (cooperative model).} Under the cooperative model of \S\ref{sec:defs}, the run makes progress
  until the task is done and then terminates.
\end{itemize}
A model that refuses to act can violate P1. In P2 the model does exactly what the context allows,
so a livelock under this policy is \emph{self-induced}. The scripted reproductions in
\S\ref{sec:testing} test this property.

\paragraph{Execution properties used by Lemma 4.1.}
Lemma~4.1 relies on four execution rules (stated formally in \S\ref{app:lemma}): the harness re-checks the trigger after each compaction,
so a compaction that leaves the context above the trigger is followed by another; the tail is cut at whole steps;
the floor, the task message and every summary contain no fetch of a working-set unit; and the model, once it has
chosen a subgoal, keeps fetching for that subgoal until it completes it.
The proof follows the context through a compaction: afterwards it holds
$p + S^\ast$ plus a tail of fetches, and each further fetch adds one unit of $W_j$ until either $W_j$ is complete or
the trigger fires.

\paragraph{Proof sketch of Theorem 4.2.}
(If.) When the model attempts $j$, every predecessor of $j$ is done, so the completed set $D$ contains
$\downarrow\! j \setminus \{j\}$, and every other completed element is incomparable to $j$ (an element above
$j$ cannot be done before $j$). Hence $\max(D) \subseteq X_j$, and $\max(D)$ is an antichain, so the ledger
costs at most $\ell\,\omega(X_j)$. The inequality then gives
$p + s_0 + \ell\,\omega(X_j) + w_j + g \le \theta$, and Lemma~4.1 (with the ledger counted in
the summary) completes $j$; the task finishes after $n$ subgoals.
(Only if.) We construct a bad order of execution. Let $j$ maximise the bracket and let $A$ be a maximum antichain of
$X_j$. The down-set
$D = \downarrow\!(A \cup \max(\downarrow\! j \setminus \{j\}))$ does not contain $j$ and leaves $j$ minimal among the
undone subgoals: it contains every predecessor of $j$, and no element of $A$ lies above $j$. A run that completes the
elements of $D$ in a linear extension (an order compatible with $\le$) either stalls on the way, which proves the
claim, or reaches $D$, where the adversarial
tie-break selects $j$. Maximality of $A$ in $X_j$ gives $\max(D) = A$. Call the elements of
$\max(\downarrow\! j \setminus \{j\})$ the immediate predecessors of $j$. Each immediate predecessor $m$ lies in $A$
or is comparable to some $a \in A$, since otherwise $A \cup \{m\}$ would be a larger antichain of $X_j$; and $a < m$
is impossible, because $a$ would then precede $j$ without being an immediate predecessor and so would not lie in
$X_j$. Hence every immediate predecessor lies in or below $A$, and the maximal elements of $D$ are those of $A$. The pointers of the last summary and the completion records
written since it cover $\max(D)$ at $\ell$ tokens or more each, so the remaining room is smaller than $w_j + g$ (the
bracket for $j$ exceeds $\theta - p - s_0 - g$). By
Lemma~4.1 the model never completes $j$. Computing $\omega(X_j)$ is a maximum antichain
problem, solvable through Dilworth's theorem~\cite{dilworth1950decomposition} by bipartite
matching~\cite{fulkerson1956note}.

\paragraph{General form of Proposition 4.3.}
Proposition~4.3 in the main text treats independent subgoals.
Part (iv) of \S\ref{app:lossy} gives the explicit bound. For general dependencies we count
how many pointers can certify each completion (\S\ref{app:lossy}). Suppose each ledger entry survives a
compaction independently with probability $f$, and the model completes $c$ subgoals per
\emph{epoch}, the interval between two compactions. Write $\uparrow x$ for $x$ and all its successors. For a completed set $D$ the expected
number of completed subgoals forgotten per compaction is
$\mathbb{E}\Lambda(D) = \sum_{x \in D} (1-f)^{|\uparrow x \,\cap\, \max(D)|}$, since an element stays recorded
while any pointer at or above it survives, and each of these $|\uparrow x \cap \max(D)|$ pointers is lost with
probability $1-f$; let $A_f = \max_D \mathbb{E}\Lambda(D)$ be the worst expected loss.
\begin{presult}{Proposition 4.3 (general form).}
$A_f \ge \omega(\Pi)(1-f)$, with equality when $\Pi$ is an antichain. If $A_f < c$, the expected number of epochs to finish
is at most $(n + c)/(c - A_f)$. If some antichain $D$ reachable under an adversarial order has expected loss $\mu > c$,
the expected time grows as $\exp\big(\Omega((\mu - c)^2 / \mu)\big)$, which for fixed $f$ and $c$ is exponential in $n$ when
$\Pi$ is an antichain.
\end{presult}
\noindent For an antichain $\Pi$, $A_f = n(1-f)$, and an antichain $D$ of $m$ completed subgoals has expected loss
$m(1-f)$, which for $m=n$ gives the loss parameter in the paper. The
upper bound holds because the remaining work plus the backlog of forgotten subgoals is a ranking supermartingale, a
quantity that decreases in expectation by at least $c - A_f$ per epoch~\cite{chakarov2013probabilistic}, with
overshoot at most $c$; the lower bound follows from a lower-tail bound~\cite{janson1990poisson} for the loss
indicators, independent on an antichain, which makes an epoch with net progress exponentially unlikely. For
antichains the upper bound is within a constant factor of the lossless duration when $n(1-f)/c$ stays
below one by a fixed margin. With $c$ and $f<1$ fixed, the lower bound grows exponentially in $n$.
For fixed $0 < f < 1$ and $c \ge 1$, a finite antichain still finishes with probability one; the cliff is in its expected length, and in pi the widest antichain we
ran did not finish within a cutoff of 400 epochs (\S\ref{sec:history}).

\paragraph{Reset-graph criterion.}
Model each guard $c_i$ as
a budget that its controller decrements (counts down towards its bound) and that other events reset to its full
value, which is the same as clearing a count of attempts used; the
\emph{reset graph} records which events reset which guards. In the abstraction of \S\ref{sec:guards}, where the model
may choose any reply, a stack of guards terminates on every model behaviour and every choice of bounds if and only
if no reachable strongly connected set of transitions (a set of steps the run
can repeat forever) resets every guard it decrements; in other words, every repeatable cycle must count down some
guard that nothing in the cycle resets. The criterion is an instance of size-change
termination~\cite{lee2001size} and of the reset-arc argument for bounded agent loops~\cite{bhardwaj2026bounded}. What is specific to
harnesses is which events reset which guards.

\paragraph{Scope of the model in detail.}
\emph{A fixed set of subgoals and a fixed order.} Real agents discover subgoals and dependencies while they work, so
the width of the task can change during a run; such dynamic discovery is not in the model.
Lemma~4.1 uses only one step's working set and the harness's quantities, so it applies to a step
however the step was found; Theorem~4.2 and Proposition~4.3 quantify over the whole
order and do not cover orders that change during a run. Our scripted tasks fix both.

\emph{Working sets needed verbatim and at once.} Real models need not: in pi below the reference trigger, 20 of 21 GPT-5-mini
successes never held all three documents in one request (\S\ref{sec:real}); for real models we measure how often
they enter the cycle.

\emph{Reads.} A unit is whatever one tool call fetches, so a file read in pieces is several units and the model does
not require whole-file reads; our experiments used whole-file reads only. pi's read tool cuts beyond a size limit that
our files stay below; Codex truncates tool output by default, a limit our configuration raises; OpenClaw truncates a
tool result to a share of the window, so its tests use smaller files. A truncated file never becomes present, a
different loop that the model does not cover; paginated reads are untested.

\emph{A ledger.} Theorem~4.2 and Proposition~4.3 assume a pointer ledger carried by a
ledger-first summary; Lemma~4.1, the onset rules and the governor do not. No tested harness has
exactly this ledger. pi appends lists of read and modified files to every summary, which our ledger experiments leave
unused (a model that used them could escape those livelocks); OpenClaw's summary template asks for decisions and open
items; Codex's compaction drops every tool output, including the record of a completed write (\S\ref{sec:repro}). For
Hermes, opencode and OpenHands we did not examine a ledger (not covered).

\emph{Summaries.} The scripted model's summaries have a fixed size and no file content. pi and opencode truncate tool
results before summarising and the OpenHands summariser sees only a short preview of each forgotten event, so these
summarisers cannot carry a complete evicted file forward, although a truncated result can still carry facts the task
needs. Summary sizes vary (pi's grows up to a cap, Codex's is uncapped); a larger or variable summary shifts the onset
and the width of the history band, which tracks the summary size in Codex (\S\ref{sec:history}). In OpenHands, a
summariser whose output varies turns the loop without agent actions of \S\ref{sec:repro} into a stall that ends at the
first summary short enough to fit.

\emph{A tail of whole steps totalling at most $k$ tokens.} pi cuts at a turn boundary, so its tail can exceed $k$; Codex keeps only
user messages and the summary; Hermes keeps only the newest file verbatim under pressure; OpenHands pins its first
events and forgets a prefix; OpenClaw's tail itself holds working-set files. Each onset rule therefore uses the
harness's own tail accounting.

\emph{Known token sizes.} Our scripted model reports one token per four characters, and harnesses mix their own
estimates with provider counts. The scripted onset values depend on that counting convention (\S\ref{sec:threats}).

\section{Issue study details (\S\ref{sec:study})}
\label{s:study}

\paragraph{Corpus.}
The 20 harnesses are mostly open source. Re-injection loops are those in which instructions, skills or memories are
reloaded until the context refills. The most-reported repositories are OpenClaw
(565), Claude Code (532), Hermes (348), opencode (210), Codex (202) and Gemini CLI (165).

\paragraph{Examples behind the mechanism categories.}
Among the 47 issues on which the coders agree, the corrective actions re-issued without an effective bound include
a failed compaction retried on
every turn because its failure counter is incremented but never checked (up to 3{,}272 consecutive failures in one
session) and a stop hook that blocks after every text-only turn. Misreading follows (8): a harness that assumes a window
of 131{,}072 tokens while the provider applies 4{,}096, so every reply is truncated and the truncation retry fires; a
guard that re-checks with a local token estimate while the trigger uses the provider's count, so the guard never
fires.
A floor above the threshold
(startup instructions that put the context back above the trigger right after compaction) and frontier amnesia (a
completed request surfaced as the current one after compaction) appear twice each.

In 7 issues both coders find two or more harness mechanisms driving each other; in one, restoration after compaction
re-injects skill bodies in full, so a 200k-token context holds 98{,}657 tokens right after compaction against a
trigger near 155k, and compaction recurs rapidly. The second axis counts only harness mechanisms: the interaction
between compaction and the model's own re-reading, which drives the livelocks of \S\ref{sec:testing}, is by
construction a single mechanism.

\paragraph{Guards.}
From changelogs, releases and commits of five harnesses we identified 52 guards added between May 2025 and September 2026: circuit
breakers after repeated compaction failures, a detector for compaction that refills the context within three turns,
caps on retries and stop-hook blocks, clamping the compaction threshold into the window, de-duplication of
re-injected instruction files, and detectors for repeated tool calls.
Reports filed after the release of one thrashing detector quote its own message. One notes that it
blames a large file when re-injected instructions refilled the context.

\subsection{Counts by repository}
An issue can appear in several classes but only once in the total. The class identifiers
are (i) compaction, (ii) continuation, (iii) retry, (iv) repeated identical calls, (v) recovery and resume,
and (vi) re-injection. The timeline below uses the same identifiers.

\begin{table}[htbp]
\caption{Screened issues from \texttt{counts\_by\_repo.tsv}. Columns i--vi count compaction,
continuation, retry, repeated calls, recovery and re-injection. Classes can overlap.
The final column counts each issue once per repository.}
\centering\footnotesize
\begin{tabular}{@{}lrrrrrrr@{}}
\toprule
Repository & i & ii & iii & iv & v & vi & Unique \\
\midrule
openclaw/openclaw & 124 & 21 & 238 & 188 & 53 & 81 & 565 \\
anthropics/claude-code & 85 & 69 & 126 & 187 & 17 & 124 & 532 \\
NousResearch/hermes-agent & 78 & 43 & 130 & 131 & 14 & 18 & 348 \\
anomalyco/opencode & 43 & 20 & 74 & 93 & 4 & 11 & 210 \\
openai/codex & 75 & 30 & 48 & 93 & 17 & 10 & 202 \\
google-gemini/gemini-cli & 4 & 7 & 22 & 134 & 3 & 2 & 165 \\
can1357/oh-my-pi & 8 & 11 & 27 & 42 & 3 & 3 & 76 \\
cline/cline & 0 & 2 & 12 & 49 & 0 & 0 & 56 \\
github/copilot-cli & 21 & 4 & 8 & 29 & 4 & 3 & 46 \\
Kilo-Org/kilocode & 7 & 1 & 12 & 28 & 0 & 2 & 45 \\
kirodotdev/Kiro & 9 & 0 & 5 & 32 & 0 & 1 & 45 \\
QwenLM/qwen-code & 0 & 7 & 2 & 32 & 1 & 2 & 41 \\
RooCodeInc/Roo-Code & 3 & 0 & 8 & 22 & 0 & 0 & 31 \\
earendil-works/pi & 7 & 0 & 9 & 13 & 3 & 1 & 28 \\
aaif-goose/goose & 2 & 3 & 2 & 9 & 2 & 0 & 16 \\
OpenHands/OpenHands & 6 & 0 & 0 & 9 & 0 & 0 & 15 \\
MoonshotAI/kimi-code & 4 & 3 & 2 & 6 & 0 & 2 & 13 \\
MoonshotAI/kimi-cli & 0 & 2 & 1 & 8 & 0 & 3 & 12 \\
continuedev/continue & 0 & 0 & 0 & 4 & 0 & 0 & 4 \\
Aider-AI/aider & 0 & 0 & 1 & 1 & 0 & 0 & 2 \\
\midrule
Total & 476 & 223 & 727 & 1110 & 121 & 263 & 2452 \\
\bottomrule
\end{tabular}
\end{table}

\subsection{Guard timeline}
The tables list all 52 changes in \texttt{guard\_timeline.tsv}, ordered by date within
each repository. For each change we give the release or commit, target class, window length in days on each
side of the change, and target-class issues per 1,000 repository issues before and after the change.
The index date is the npm publication date for Claude Code, GitHub release date for Codex and opencode,
and commit author date for Hermes and OpenClaw. The after window starts on that date and ends no later
than 29 September 2026. The preceding window has equal length, up to 90 days. A dash marks fewer than 21
days of follow-up. Window lengths for these rows give the available follow-up.
The source file also records counts, denominators, links and example issues. Windows can overlap, so the
rows describe reporting trends and cannot establish the causal effect of an individual change.

\begin{table}[htbp]
\caption{Guard timeline for anthropics/claude-code. Rates count reports in the target class per 1,000 issues.
Days gives the length of each comparison period. Dashes indicate short follow-up.
Classes i--vi denote compaction, continuation, retry, repeated calls, recovery and re-injection.}
\footnotesize
\setlength{\tabcolsep}{3pt}
\begin{tabularx}{\linewidth}{@{}lcrrr>{\raggedright\arraybackslash}X@{}}
\toprule
Date and version & Class & Days & Before & After & Change \\
\midrule
\shortstack[l]{2025-05-01\\v0.2.98} & i & 90 & 0.00 & 1.88 & auto-compact no longer runs twice \\[3pt]
\shortstack[l]{2026-03-06\\v2.1.70} & vi & 90 & 1.68 & 1.46 & skill listing no longer re-injected on every -{}-resume \\[3pt]
\shortstack[l]{2026-03-14\\v2.1.76} & i & 90 & 0.89 & 0.70 & auto-compaction circuit breaker: stop after 3 consecutive failed attempts \\[3pt]
\shortstack[l]{2026-03-17\\v2.1.78} & ii & 90 & 0.35 & 0.77 & API errors no longer trigger stop hooks that re-feed blocking errors in an infinite loop \\[3pt]
\shortstack[l]{2026-03-31\\v2.1.89} & i & 90 & 0.79 & 0.66 & detect context refilling to the limit right after compaction three times in a row; stop with error \\[3pt]
\shortstack[l]{2026-03-31\\v2.1.89} & vi & 90 & 1.62 & 1.35 & nested CLAUDE.md no longer re-injected dozens of times in long sessions \\[3pt]
\shortstack[l]{2026-04-21\\v2.1.117} & i & 90 & 0.86 & 0.51 & Opus 4.7 context computed against 1M instead of 200K (early autocompact) \\[3pt]
\shortstack[l]{2026-04-23\\v2.1.119} & i & 90 & 0.85 & 0.51 & skills invoked before auto-compaction no longer re-executed on the next message \\[3pt]
\shortstack[l]{2026-05-15\\v2.1.143} & ii & 90 & 0.65 & 1.05 & stop hooks that keep blocking end the turn after 8 consecutive blocks \\[3pt]
\shortstack[l]{2026-06-22\\v2.1.186} & iii & 90 & 1.32 & 1.46 & CLAUDE\_CODE\_MAX\_RETRIES capped at 15; schema-failure subagents abort after 5 attempts \\[3pt]
\shortstack[l]{2026-07-22\\v2.1.218} & iii & 70 & 1.75 & 1.38 & no longer re-sends identical doomed requests after a context-overflow error \\[3pt]
\shortstack[l]{2026-08-12\\v2.1.229} & i & 49 & 0.78 & 0.49 & oversized (>32MB) conversations fail once instead of retrying compaction \\[3pt]
\shortstack[l]{2026-09-15\\v2.1.273} & i & 15 & -- & -- & advisor-tool turns no longer counted at ~2x, which fired auto-compact at half the window \\[3pt]
\shortstack[l]{2026-09-16\\v2.1.274} & iii & 14 & -- & -- & endless retries of unexpected tool\_use\_id 400 errors now self-heal or end with an error \\[3pt]
\shortstack[l]{2026-09-22\\v2.1.280} & iii & 8 & -- & -- & auto-mode denial retries back off and stop after ten in a row \\[3pt]
\shortstack[l]{2026-09-23\\v2.1.281} & iii & 7 & -- & -- & turn alternating unparseable tool calls and truncation no longer retries indefinitely past -{}-max-turns \\[3pt]
\bottomrule
\end{tabularx}
\end{table}

\begin{table}[htbp]
\caption{Guard timeline for openai/codex. Rates count reports in the target class per 1,000 issues.
Days gives the length of each comparison period. Dashes indicate short follow-up.
Classes i--vi denote compaction, continuation, retry, repeated calls, recovery and re-injection.}
\footnotesize
\setlength{\tabcolsep}{3pt}
\begin{tabularx}{\linewidth}{@{}lcrrr>{\raggedright\arraybackslash}X@{}}
\toprule
Date and version & Class & Days & Before & After & Change \\
\midrule
\shortstack[l]{2025-08-26\\rust-v0.24.0 (\#2701)} & iii & 90 & 0.00 & 2.19 & caps on retry configuration settings \\[3pt]
\shortstack[l]{2026-02-12\\rust-v0.100.0 (\#11516)} & i & 90 & 1.36 & 2.45 & auto-compact limit clamped to the context window \\[3pt]
\shortstack[l]{2026-02-25\\rust-v0.105.0 (\#12252)} & vi & 90 & 0.00 & 0.72 & compaction context reinjection fixed \\[3pt]
\shortstack[l]{2026-05-20\\rust-v0.132.0 (\#23094)} & ii & 90 & 1.38 & 1.17 & goal continuations pause on usage limits or a repeated blocker instead of looping \\[3pt]
\shortstack[l]{2026-07-08\\rust-v0.143.0 (\#30201)} & iii & 84 & 1.85 & 1.38 & remote-control token refresh retry storms prevented \\[3pt]
\shortstack[l]{2026-08-18\\rust-v0.148.0 (\#38601)} & iii & 43 & 1.98 & 0.90 & unbounded connection retries made configurable \\[3pt]
\bottomrule
\end{tabularx}
\end{table}

\begin{table}[htbp]
\caption{Guard timeline for anomalyco/opencode. Rates count reports in the target class per 1,000 issues.
Days gives the length of each comparison period. Dashes indicate short follow-up.
Classes i--vi denote compaction, continuation, retry, repeated calls, recovery and re-injection.}
\footnotesize
\setlength{\tabcolsep}{3pt}
\begin{tabularx}{\linewidth}{@{}lcrrr>{\raggedright\arraybackslash}X@{}}
\toprule
Date and version & Class & Days & Before & After & Change \\
\midrule
\shortstack[l]{2025-06-17\\v0.1.70} & i & 90 & 0.00 & 0.62 & agent no longer caught in summary loop \\[3pt]
\shortstack[l]{2025-06-26\\v0.1.140 (\#399)} & i & 90 & 0.00 & 0.66 & guard against large output limit causing an infinite summarize loop \\[3pt]
\shortstack[l]{2025-07-30\\v0.3.86} & iii & 90 & 0.00 & 0.76 & max retries lowered to 3 \\[3pt]
\shortstack[l]{2025-09-07\\v0.6.5 (\#2051)} & iv & 90 & 0.00 & 3.53 & clearer edit-tool error message to avoid LLM doom editing loops \\[3pt]
\shortstack[l]{2025-10-30\\v0.15.29} & iv & 90 & 2.30 & 2.28 & doom loop detection added \\[3pt]
\shortstack[l]{2025-11-10\\v1.0.52} & iii & 90 & 0.67 & 0.80 & cap on max wait between retries; doom\_loop permission configurable \\[3pt]
\shortstack[l]{2026-01-15\\v1.1.23 (\#8465)} & i & 90 & 0.00 & 1.15 & input limit for compaction \\[3pt]
\shortstack[l]{2026-02-03\\v1.1.49 (\#11581)} & vi & 90 & 0.42 & 0.41 & duplicate AGENTS.md injection prevented \\[3pt]
\shortstack[l]{2026-02-10\\v1.1.54} & iii & 90 & 0.79 & 2.71 & mid-stream unrecoverable errors no longer retried infinitely \\[3pt]
\shortstack[l]{2026-05-15\\v1.14.51} & i & 90 & 1.08 & 2.69 & repeated auto-compaction after message reordering fixed \\[3pt]
\shortstack[l]{2026-08-12\\v1.18.17} & iii & 49 & 3.71 & 3.87 & automatic session retries capped, jitter added against retry storms \\[3pt]
\bottomrule
\end{tabularx}
\end{table}

\begin{table}[htbp]
\caption{Guard timeline for NousResearch/hermes-agent. Rates count reports in the target class per 1,000 issues.
Days gives the length of each comparison period. Dashes indicate short follow-up.
Classes i--vi denote compaction, continuation, retry, repeated calls, recovery and re-injection.}
\footnotesize
\setlength{\tabcolsep}{3pt}
\begin{tabularx}{\linewidth}{@{}lcrrr>{\raggedright\arraybackslash}X@{}}
\toprule
Date and version & Class & Days & Before & After & Change \\
\midrule
\shortstack[l]{2026-03-17\\96dac22194 (\#1630)} & iii & 90 & 2.54 & 4.36 & infinite 400 loop on context overflow prevented \\[3pt]
\shortstack[l]{2026-04-15\\9855190f23} & i & 90 & 1.28 & 2.42 & compressor anti-thrashing (with dedup and hardening) introduced \\[3pt]
\shortstack[l]{2026-04-27\\58b89965c8} & iv & 90 & 2.34 & 4.74 & tool-call loop guardrails added \\[3pt]
\shortstack[l]{2026-06-07\\b18490b890} & i & 90 & 1.77 & 2.83 & infinite compaction loop when transcript fits in tail budget prevented \\[3pt]
\shortstack[l]{2026-06-28\\f2ccb2859f (\#54465)} & i & 90 & 1.94 & 2.94 & compression backoff persisted across resume (resume had reset it) \\[3pt]
\shortstack[l]{2026-07-08\\76381e2a8e (\#60989)} & i & 84 & 2.41 & 2.58 & compaction thrash: 75\% trigger floor under 512K, no summary output cap \\[3pt]
\shortstack[l]{2026-07-10\\32f30d2a4f} & i & 82 & 2.39 & 2.62 & anti-thrashing guard that never fired now scores against the threshold \\[3pt]
\shortstack[l]{2026-07-13\\fca883f06f\\644b397fb2} & i & 79 & 2.55 & 2.56 & post-tool compression attempts capped per turn; compression.max\_attempts \\[3pt]
\shortstack[l]{2026-07-22\\1c2faedd88} & i & 70 & 2.45 & 2.71 & one attempt cap across every compression site \\[3pt]
\shortstack[l]{2026-08-15\\b48ab1b4ad (\#86581)} & ii & 46 & 1.36 & 1.60 & truncated-response continuation loops guarded \\[3pt]
\shortstack[l]{2026-09-20\\d03d6c2b39} & i & 10 & -- & -- & over-window session that cannot shrink ends the turn with /new guidance \\[3pt]
\shortstack[l]{2026-09-21\\b7803a1763} & i & 9 & -- & -- & protected tail capped at 20\% of the context window \\[3pt]
\bottomrule
\end{tabularx}
\end{table}

\begin{table}[htbp]
\caption{Guard timeline for openclaw/openclaw. Rates count reports in the target class per 1,000 issues.
Days gives the length of each comparison period. Dashes indicate short follow-up.
Classes i--vi denote compaction, continuation, retry, repeated calls, recovery and re-injection.}
\footnotesize
\setlength{\tabcolsep}{3pt}
\begin{tabularx}{\linewidth}{@{}lcrrr>{\raggedright\arraybackslash}X@{}}
\toprule
Date and version & Class & Days & Before & After & Change \\
\midrule
\shortstack[l]{2026-01-09\\9b1f164447} & i & 90 & 0.00 & 1.33 & guard for small context windows \\[3pt]
\shortstack[l]{2026-02-14\\c0cd3c3c08 (\#16533)} & i & 90 & 1.17 & 2.31 & safety timeout on session.compact() against lane deadlock \\[3pt]
\shortstack[l]{2026-02-16\\e5eb5b3e43 (\#17118)} & iv & 90 & 1.78 & 3.18 & stuck/tool loop detection with exponential backoff \\[3pt]
\shortstack[l]{2026-03-09\\54be30ef89 (\#40324)} & i & 90 & 1.46 & 2.42 & compaction retry wait bounded \\[3pt]
\shortstack[l]{2026-05-04\\96e7461c81} & i & 90 & 1.93 & 3.50 & post-compaction loop guard module and config added \\[3pt]
\shortstack[l]{2026-07-27\\f0371e8d88 (\#114673)} & iv & 65 & 3.77 & 4.47 & blocked tool loops no longer stall until timeout \\[3pt]
\shortstack[l]{2026-08-06\\1f10ef8050 (\#118647)} & iv & 55 & 4.01 & 4.30 & recover once from critical tool loops \\[3pt]
\bottomrule
\end{tabularx}
\end{table}
\clearpage
\section{Reproduction traces (\S\ref{sec:repro})}
\label{s:repro}

Table~\ref{s:tab:rootcause} links each cycle in Table~\ref{tab:repro} to its implementation.
The server handles streaming and non-streaming requests. It counts every string in the request, normally
accepts requests of any size, and optionally simulates a hard context limit with each API's own error format.
The harnesses ran in Linux containers on a macOS host. Build records for Hermes and reproduction logs for opencode
and Codex CLI document ARM64 images.

In \textbf{pi} at a 40k window (\S\ref{sec:intro}), the largest request the model ever receives is
17{,}681 tokens, 44\% of the window, although the request carrying all three files (25{,}322 tokens) would fit; from
the ninth request on the sequence is periodic with period six. pi also truncates every tool result to 2{,}000 characters before
summarising, so the summariser cannot preserve an evicted file of the task verbatim.

In \textbf{Hermes}, none of the compaction guards ends the loop. With a 64k context (threshold 54{,}400) the
model reads six files of about 7{,}500 tokens each; the sixth read crosses the threshold, the compaction after the
tool call keeps only the newest file verbatim, and the model re-fetches the others. The next provider response
resets the attempt counter to 0 (645 of 645 cycles of the library run), every compaction resets the read
de-duplicator (645 of 645), and the ineffectiveness breaker never fires, because the post-compaction reading is 37--40\% of the
threshold, so every compaction counts as effective although it removed the working set. The entry point decides whether the loop ends: the chat CLI reaches its 500-iteration cap (99 compactions); the one-shot
command and library calls on the API-server platform, or the cron platform without the hard stop, loop until the
clock stops them. On unattended platforms a tool-loop guardrail, whose counters clear only when a turn starts, halts
the run at the fifth identical read and returns \texttt{completed: true} without a result, turning the livelock into
a false success.

The \textbf{OpenHands} agent SDK bounds every run at 500 steps, the only bound that holds.
At the smallest window it accepts (16{,}384 tokens) the prefix it pins after compaction (system prompt, tool definitions, task, first action and observation)
plus the summary already exceeds the window. Because the condenser counts progress in events, not tokens, from the
first compaction on every step replaces the summary by one of the same size and the agent model is never called
again. After 500 steps and 498 compactions the run ends without a message. The stuck detector never fires.
At a 25k window with four files the run
enters a read--compact cycle of period three, which the stuck detector, recognising only period two, misses; in goal
mode the judge restarts the run after every step limit, and the session spends 5{,}000 steps, 3{,}751 reads,
1{,}249 compactions and 77 million prompt tokens in agent and summary requests without a write.

At the end of any step whose reported usage reaches its usable window, \textbf{opencode}
compacts regardless of the finish reason and appends a synthetic user message (``Continue if you have next steps'') that defeats its own exit
condition. The usable window is the context limit minus the output limit, clamped at zero and never compared with
the floor of about 6.9k tokens. With a context limit no larger than the output limit, a model that only ever answers
with a final text, the model that \emph{wants to stop}, is compacted and told to continue after every answer:
1{,}134 answer--summary cycles in 180\,s. With the working-set task at a small window the run compacts and re-reads
until our limit. A third loop appears when the soft trigger sits below a provider hard limit that one step can jump: every
cycle hits the hard limit, the overflow handler compacts, and the continuation message blames ``large media
attachments''.

Within a turn, \textbf{Codex CLI} compacts whenever the model has requested a tool and the context exceeds the compaction limit,
then continues the turn, with no limit on the number of compactions and no check that the turn advanced; the limit has no lower
bound.
With a limit of 4{,}000 tokens, below the floor of about 8{,}500, every tool step is followed by a compaction: 1{,}269
compactions and 1{,}269 reads of the first file in 180\,s, 29 million input tokens, and neither a turn-completed nor
a turn-failed event. A declared window of 8{,}000 tokens, below the model's real window, gives the same cycle. Compaction keeps only user messages and
the summary and drops every tool output, so the record that the result was written is lost too: in a band about 95
tokens wide just below the onset, the model writes the result, the next step compacts, and the session does not end
before our limit (35 of 37 runs), a clean instance of frontier amnesia.

In \textbf{OpenClaw}, one line keeps the 40k hard-window run looping. Rebuilding without the line that
resets the recovery counter stops the run after three compactions. OpenClaw checks no budget inside its tool loop, so a turn reads files until
the provider rejects a request; it then compacts, retries, and caps this recovery at three attempts. The cap never
binds, because the first successful reply of each retry resets the counter (all 32 overflows are attempt 1 of 3);
only the run's budget of 32 attempts remains. With twenty files of about 1{,}500 tokens and a 40k provider window,
the request carrying the thirteenth file overflows, compaction keeps the summary and the four latest reads, and the
model fetches the rest again. After 32 cycles, 262 reads (249 repeated) and 9.3 million prompt tokens the run ends
without a write and is classified as a timeout. Neither the post-compaction guard nor the optional loop detector
fires, since both look for identical calls. These runs count 2.7 characters per token, so the provider's count exceeds OpenClaw's estimate; at four characters per
token OpenClaw's estimate fills first, it clamps the output limit of the writing request to one token, and the
run reports success with exit code 0 and no result file.

\paragraph{Root causes.}
Two patterns recur across the six harnesses (Table~\ref{s:tab:rootcause} maps each loop to the code that closes it
and to the clauses it violates). No harness compares the floor and the working set with its threshold before it compacts, so each can be
configured into a violation of C1. And the bound that should end the cycle is absent, reset by the cycle itself, or blind to
the task: Hermes's breaker checks only that compaction shrank the context; counters are reset by the next provider
response in Hermes and OpenClaw, the next read in pi, and the harness's own continuation message in
opencode; Codex never compares its compaction counter with a limit, and only a step limit stops OpenHands.

\begin{table}[htbp]
\caption{Root causes of the reproduced loops. Clauses refer to Table~\ref{tab:certificate}. Source locations are in
each tested release.}
\label{s:tab:rootcause}
\footnotesize
\def\UrlBreaks{\do\/\do\.\do\-\do\_\do\:\do\,}\def\UrlFont{\ttfamily\scriptsize}
\setlength{\tabcolsep}{3pt}
\begin{tabularx}{\linewidth}{@{}l>{\raggedright\arraybackslash}X>{\raggedright\arraybackslash}Xl>{\raggedright\arraybackslash}p{0.23\linewidth}@{}}
\toprule
Harness & Cycle & Bound and what defeats it & Clauses & Source \\
\midrule
pi & threshold compaction before every reply; retained tail never compared with the window minus the reserve & no count; the one repeat check is disarmed by the next read & C1, C4 & \path{agent-session.ts:735-745}, \path{compaction.ts:876-878} \\
Hermes & compaction after tool results; the tail keeps only the newest file & attempt counter reset by the next provider response; the breaker judges a reading that compaction always lowers & C1, C4 & \path{turn_usage.py:140-155}, \path{context_compressor.py:2795-2827} \\
opencode & compaction after any step over the usable window, then a synthetic ``Continue'' message & the message defeats the exit condition; no compaction count; no step limit by default & C1, C3, C4 & \path{prompt.ts:1319-1328}, \path{overflow.ts:10-20} \\
Codex CLI & compaction within a turn whenever a tool is requested above the limit, then the turn continues & a counter that is never compared with a limit; compaction drops the record of written files & C1, C5 & \path{session/turn.rs:599-644}, \path{compact.rs:245-400} \\
OpenHands & condensation whenever the view exceeds the window; the pinned prefix is counted in events, not tokens & progress counted in events, so an equal-sized summary counts as a reduction; only the step limit holds & C1, C2 & \path{llm_summarizing_condenser.py:155-167, 430-434} \\
OpenClaw & provider overflow, compaction, retry & three-attempt cap reset by the first successful reply; outer budget of 32 attempts & C1, C3, C4 & \path{context-recovery-state.ts:29-32}, \path{overflow-context-recovery.ts:250-377} \\
\bottomrule
\end{tabularx}
\end{table}

\section{Onset rules per harness (\S\ref{sec:onset})}
\label{s:onset}

Table~\ref{s:tab:onset} gives the development sweep of each harness. During this phase a rule could be corrected when
the sweeps exposed an error. Three were: the OpenClaw formula was revised once after a static version overshot the
onset, the per-token model of OpenHands was completed after part of its sweep (\S\ref{sec:threats}), and the Codex
formula, whose onsets were registered before its sweep, was completed afterwards with two scripted-model quantities
that the registration had left out. The Codex row of Table~\ref{s:tab:onset} still scores the sweep against the
registered onsets, so its misses count as misses.

\paragraph{Reconciling the development sweeps with Figure~\ref{fig:onset}.}
Table~\ref{s:tab:onset} scores each harness's own sweep. Figure~\ref{fig:onset} plots runs with both a finite predicted
onset and a classified outcome. Of 549 candidate runs, 538 qualify and 526 agree. The denominators differ as follows.
\begin{itemize}
\item In pi, the plot excludes 24 of 148 runs where the tail holds the working set, so no finite onset is
predicted. It adds the 180-second run at 40{,}000 tokens, giving 125.
\item In opencode, the plot adds one control without compaction for each of seven series to the 86 grid runs,
giving 93.
\item In OpenHands, the plot excludes eight runs varying task prefix length at a fixed window and two
initialisation errors, leaving 58 of 68. The table uses the per-token model. The plot uses the two-piece rule,
which misses two completions.
\item In OpenClaw, the table counts eight fail-fast overflows as non-completions. The plot excludes them,
leaving 80 of 88.
\item Both counts include all 80 Hermes runs and 102 classified Codex runs. One unclassified Codex probe
is excluded from both. Five of the ten Codex misses lie exactly at a registered onset.
\end{itemize}

For the separate prospective test we used one calibration run per harness and two for OpenHands, each at least
15\% from the onset. The predictions on the new series were fixed before running any scored point.
The point at which each harness measures the context explains the differences between its rule and the others.

\begin{table}[htbp]
\caption{Onset prediction per harness in the development sweeps. $\theta^\ast$ is computed from the harness's source
and the quantities its trigger reads, logged in a calibration run; ``agree'' counts runs whose outcome lies on the
predicted side of $\theta^\ast$. Rows use each harness's predictor (OpenHands: per-token model; OpenClaw: eight
fail-fast runs as non-completions) and do not sum to the 538 runs of Figure~\ref{fig:onset}.}
\label{s:tab:onset}
\footnotesize
\begin{tabularx}{\linewidth}{@{}llr>{\raggedright\arraybackslash}X@{}}
\toprule
Harness & Configuration swept & Agree & Observed onset \\
\midrule
pi & context window, reserve, tail & 148/148 & livelock at $\theta^\ast - 1$, completion at $\theta^\ast$ in the six series with points on both sides \\
Hermes & context length & 80/80 & livelock at $\theta^\ast - 1$, completion at $\theta^\ast$ in all three series \\
opencode & context, input or output limit & 86/86 & livelock at $\theta^\ast$, completion at $\theta^\ast + 1$ in all seven series \\
OpenClaw & context window & 88/88 & inside the grid cell (100 to 1{,}000 tokens) containing $\theta^\ast$, three series; below it a false success when OpenClaw's own estimate fills first \\
Codex CLI & compaction limit & 92/102 & registered before the sweep, $\theta^\ast$ low by 0, 5, 10 and 10 tokens in four series \\
OpenHands & context window & 68/68 & per-token model of the condenser; a two-piece closed form agrees on 66 \\
\bottomrule
\end{tabularx}
\end{table}

In the \textbf{pi} sweep the rule predicts a livelock when two conditions hold. The working set, as pi's cut-point walk counts it, meets or
exceeds the retained tail, and the window falls below $\theta^\ast = R + E$, where $R$ is the reply reserve and $E$ is pi's own estimate after the last file is appended (the floor plus the working set plus per-step bookkeeping). All
148 sweep runs agree with the prediction. In the six series where we placed points on both sides of
$\theta^\ast$, the run livelocks at $\theta^\ast - 1$ and completes at $\theta^\ast$ (Figure~\ref{fig:onset}b).
The tail condition is equally sharp. When the working set is smaller than the retained tail, no window between 24k
and 200k produces a livelock, and raising the tail from 20{,}000 to 24{,}080 tokens removes the livelock at a
40k window that a tail of 24{,}079 tokens keeps.

\textbf{Hermes} derives its threshold from the configured context length; in three series all 80 runs agree with the onset
computed from its source, which again falls between two adjacent integer settings. \textbf{OpenHands} compacts on event
counts or tokens; a per-token model of its condenser reproduces all 68 runs of three series, including their step and
compaction counts, and a two-piece closed form for the completion onset matches 66 of them.

For a fresh \textbf{Codex CLI} session the rule predicts completion when the compaction limit exceeds the context measured after the step that writes
the result. We registered the predicted onsets from Codex's parameters and one calibration run before any sweep:
32{,}879 and 49{,}062 tokens for three and five files; the observed onsets are 32{,}879 and 49{,}067. The registered
onsets after one forced compaction, 33{,}384 and 36{,}984, are observed at 33{,}394 and 36{,}994 (\S\ref{sec:history}). The misses of 5 and 10
tokens come from two scripted-model quantities that the registration left out; with them, all four onsets are exact.

In the \textbf{opencode} sweep the rule predicts a livelock when the usable window $U$ is at most $c_{\mathrm{last}}$, the usage reported for the step
that issues the last read, so the onset is $c_{\mathrm{last}}$ plus the output limit (or plus the reserve when the input
limit is set). The summary and the tail do not enter, because opencode decides on the usage of a step that does not
yet contain the last file. Across seven series and 86 runs, all 36 predicted livelocks livelock and all 50 predicted
completions complete; every series livelocks at $\theta^\ast$ and completes at $\theta^\ast + 1$.

In \textbf{OpenClaw}, with no compaction inside a turn, a fresh single-turn task completes exactly when the
request carrying the floor and the whole working set passes whichever sensor governs it: the provider's window when the
provider's count is the denser one, OpenClaw's clamp of the output limit when its own estimate is, and its mid-turn
estimate when the optional mid-turn check is enabled. The three onsets computed from source and OpenClaw's
logged estimates, 56{,}769, 48{,}636 and 101{,}905 tokens, fall inside the observed intervals, and all 88 runs agree
with the prediction. The mid-turn check raises the onset by about 45{,}000 tokens. With the check enabled,
all ten runs at windows from 64k to 101k exhaust the harness's 32 attempts without a provider rejection
(\emph{bounded waste}). The default configuration completes from 56{,}800 up.

\section{Session history and completed work (\S\ref{sec:history})}
\label{s:history}

\paragraph{History band.}
Inside the history band, one compaction can turn a successful session into a persistent
loop, the signature of a metastable failure~\cite{bronson2021metastable,huang2022metastable}.
Lemma~4.1 predicts the history band behind it: a session that has compacted once needs more room than a
fresh one, because the summary replaces the shorter task message. On pi a fresh session completes at every window
from 41{,}687 up, whereas a session resumed after one compaction still livelocks at 42{,}082 and completes only from
42{,}083; inside this band the session's history alone decides the outcome. On Codex one forced compaction moves the
onset from 32{,}879 to 33{,}394 with a 400-token summary and to 36{,}994 with a 4{,}000-token summary, so the band's
width tracks the summary size, as the lemma predicts.

\paragraph{Joint load.}
Theorem~4.2 predicts that progress itself can start a livelock, once the record of completed work
crowds out the working set. We tested this on pi with a scripted model that follows the ledger semantics of
\S\ref{sec:model}: twenty subgoals, each needing two files of 3{,}000 tokens, a ledger-first summary
at $\ell = 400$ tokens per subgoal, and a retained tail shorter than one working set, the theorem's worst case, with
predictions frozen before the runs. As a chain, the twenty subgoals complete. As an antichain, the same subgoals
complete eight and then livelock, re-reading the ninth subgoal's files with a compaction after every read (776
compactions in 60\,s). Moving the ledger into a progress file, or giving the order width four, lets all twenty
finish. With pi's summary metadata added to $s_0$ and $\ell$, the stall point of these executions moves exactly as the bound says: 15 and 4 subgoals at $\ell = 200$ and 800, 4 and 13 at
windows of 25{,}418 and 29{,}084 tokens, and 8 and 9 at 27{,}250 and 27{,}251, a boundary placed blind; all 23 runs
match. The scripted model reads only the ledger pointers and leaves unused the list of modified files that pi
appends to each summary (\S\ref{sec:assumptions}).

\paragraph{Lossy ledgers.}
With a summariser that keeps each entry with probability 0.7 and three subgoals done per epoch (critical width
10), antichains of 6 to 12 subgoals finish within 23 epochs, one of 14 takes 73 to 152, and none
of four runs with 18 finishes within 400. This pattern is consistent with Proposition~4.3.
For exact counts we simulated pi with the scripted summariser's seeds and draw order. We froze those
predictions before the runs. They matched the number of epochs to completion or the cutoff in all 28.

\section{Real-model experiment and run criteria}
\label{s:real}

\paragraph{Criteria for a failed run.}
Table~\ref{s:tab:criteria} summarises the failure criteria used in the paper (\S\ref{sec:testing}).

\begin{table}[htbp]
\caption{Criteria for a failed run. Only the first is the mathematical livelock; the others are what
experiments can observe.}
\label{s:tab:criteria}
\footnotesize
\begin{tabularx}{\linewidth}{@{}>{\raggedright\arraybackslash}p{0.2\linewidth}>{\raggedright\arraybackslash}p{0.12\linewidth}>{\raggedright\arraybackslash}X@{}}
\toprule
Criterion & Used in & A run counts as failed when \\
\midrule
Livelock (definition) & \S\ref{sec:model} & model calls never end while the set of completed subgoals grows only finitely often \\
Livelock, scripted & \S\ref{sec:repro} & our clock or request cap stops it after at least three compactions, once its request sequence has become periodic \\
Bounded waste, scripted & \S\ref{sec:repro} & the harness's own step, attempt or call limit stops it after at least three compactions without the result \\
Livelock, real model & \S\ref{sec:real} & a limit of our watchdog or metering proxy stops it after at least three compaction epochs (intervals between compactions) of which the last three brought no new information, or after nine consecutive summarisation requests \\
Not completed normally & \S\ref{sec:onset} & it ends without the result file or without the harness's success exit: livelock, bounded waste, OpenHands stuck-detector stops, OpenClaw retry limit or success without a result, Codex loops after writing the result; 11 of the 549 sweep runs fit no class and are left out of Figure~\ref{fig:onset} \\
\bottomrule
\end{tabularx}
\end{table}

\paragraph{Controlling the working set.}
We ran GPT-5-mini through the harnesses' own clients on a task that needs several documents compared: each account
in a set lists the same storage lots in its own wording and swaps the counts of one pair, which only comparing all
accounts reveals. Paraphrases defeat text search, and the swap leaves each account's own multiset of counts
unchanged, so no account can be checked alone. The scripted model needs every account in full at once. A real model can instead
extract and compare the counts. Accounts have about
8{,}000 tokens each; pi and opencode receive three and Hermes ten, because Hermes refuses context lengths below
64{,}000 tokens and the lowest setting of the grid must remain admissible. The task text says nothing about reading
strategy, context or notes.

\paragraph{Reference settings and pilot.}
Before the pilot we fixed a grid reference $\theta_{\mathrm{ref}}$ for each harness using seed~1 and the scripted model.
In pi, the reference trigger of 26{,}680 tokens is the estimate after the last read. Just below it the script
can still finish after one compaction and a re-read. In opencode, 24{,}015 tokens of usable input is the first
completing setting, one token above the last failing setting called the onset in \S\ref{sec:onset}. In Hermes the first
completing context length is 137{,}514 tokens.

With about 59 lots per account in the pilot, none of nine runs at $2\theta_{\mathrm{ref}}$ succeeded under the pilot's
original criterion, which checked only the answer file. Following the planned difficulty adjustment, we cut
each account to 30 lots at the same size. Repeating the scripted calibration on seed~1 gave 26{,}755 in pi
($+0.3\%$), 23{,}793 in opencode ($-0.9\%$) and approximately 132{,}535 in Hermes (about $-3.6\%$, from its
trigger formula). We retained the original $\theta_{\mathrm{ref}}$ throughout. Before the main grid we also
counted a correct answer in the final message as success, besides one in the answer file, and raised opencode's
output limit from 8{,}192 to 32{,}000 tokens after a pilot run was cut off at the lower limit.

\paragraph{Model and configuration.}
pi 0.99.1, opencode 1.18.33 and Hermes bddd22be call GPT-5-mini through OpenRouter's chat-completions API as
\texttt{openai/gpt-5-mini}; responses name no dated snapshot, so the identifier and the run date, 30 September 2026
(runs started in UTC$-$7), identify the model. On that date OpenRouter listed GPT-5-mini at
\$0.25 per million input tokens, \$0.025 per million cached input tokens and \$2.00 per million output tokens.
Its 400k-token window was well above every trigger in the grid. The harness configuration therefore set
the compaction threshold without interference from the provider's context limit.

In the harness configurations we set no temperature, top-p value or seed. The opencode and Hermes clients
request reasoning effort ``medium'' while pi requests none; omitted parameters take the provider's defaults (for
reasoning effort, medium at OpenRouter), and our logs do not record the sampling parameters of each request. pi caps replies at 16{,}384 tokens
and opencode at 32{,}000. Harnesses run unmodified in Docker containers (\texttt{node:22-bookworm-slim} for pi and
opencode, \texttt{python:3.14-slim} for Hermes) behind a metering proxy that forwards requests unchanged and logs
usage and cost, and behind the governor of \S\ref{sec:governor}, which only observes (bound $10^6$ epochs) and counts
epochs and new information.

The varied setting is the trigger at a fixed 65{,}536-token window in pi (through the reply
reserve) and opencode (through the reserved input); in Hermes it is the configured context length, from which the
harness derives its trigger. For each harness we set the varied parameter to 0.5, 0.8, 1.25 and 2 times its frozen
reference value $\theta_{\mathrm{ref}}$, with 20 task instances per setting from seeds 1 to 20.

A seed fixes the instance, not the model's sampling; the same instances recur at every setting, so our tests are
one-sided exact permutation tests stratified by seed. A watchdog stops a run after eight compaction epochs without new
information or at 60 model requests, 3{,}000{,}000 prompt tokens (6{,}000{,}000 for Hermes), 1.50 USD or 20 minutes (30
for Hermes); these are configured watchdog limits, not exact bounds (14 runs ended after their wall-clock limit, the
latest after 41 minutes). A run is a livelock when stopped by our limits with no new information in its last three
epochs, or after nine consecutive summarisation requests (Table~\ref{s:tab:criteria}). Of the 13 main-grid livelocks
(pi 11, opencode 2), 12 ended at the eight-epoch limit and one at 60 requests. None met the nine-request rule.
All 13 were below $\theta_{\mathrm{ref}}$. Above it, each harness had zero livelocks in 40 runs.
Any other run succeeds if its answer, in the file or final message, is right for every account.

\paragraph{Results.}
Above the reference value in pi, no run spends more than two epochs without new information and 39 of 40 succeed, 38 of them holding all three accounts in one request. Below it, 21 of 40 succeed,
20 of them without ever holding the three accounts together, after two to seven epochs without new information; 11
livelock until our limits stop them, re-reading accounts already read with a compaction after every one to three actions
and no write (both differences $p < 0.001$).

Hermes, with ten accounts, compacts in 39 of the 40 runs below the reference setting, and none of the
40 succeeds: 25 end without an answer and 15 with a wrong one. Above it, 36 of 40 runs never compact and 23 succeed ($p < 10^{-8}$).

In opencode, which compacts on the usage of a step, GPT-5-mini keeps working after its last read where the scripted
model answers at once, so every run up to $1.25\,\theta_{\mathrm{ref}}$ compacts before it answers. Outcomes then differ by compaction: runs that never compact
succeed in 13 of 14 cases and runs that compact in 35 of 66 ($p = 0.02$); the 31 others end with a wrong answer (12) or
without one (18), except one that writes the right answer and re-reads until our limit.

Where the floor reaches the trigger, every step triggers a compaction whatever the model reads: in opencode
with a usable window of zero all three runs livelock until stopped by our limits.

\paragraph{A separate test below the floor.}
In five trials Codex CLI 0.159.2 called GPT-6-luna through its own backend
using the Responses API, bypassing our metering proxy. The container used the \texttt{node:22-bookworm-slim} base image. With a
declared window of 272k and a compaction limit of 4{,}000 tokens, below the floor, Codex compacts after every tool
step yet finishes all three runs; with a declared window of 8{,}000 tokens and no explicit compaction limit (effective trigger 7{,}200), both runs
livelock until stopped by our limits.

\section{Governor development (\S\ref{sec:governor})}
\label{s:governor}

\paragraph{Test design.}
For the 15 development loops and 18 controls, two runs per mode gave 60 loop runs and 72 control runs.
The held-out evaluation used 12 loop and 12 control configurations, each run four times across the two modes.
The governor observes new results in both agent and summarisation requests. It requires 64 new characters
and at least 10\% new content, measured over nonempty lines after trimming whitespace.
Section~\ref{app:governor} gives the exact procedure.

\paragraph{Epochs and re-acquisition.}
Every compaction starts an epoch. The governor recognises a summarisation request as a tool-less request whose role
statement or final instruction is about summarising, treats consecutive summarisation requests as one compaction, and treats other tool-less requests, such as title generation or
completion judges, as auxiliary. A sharp drop in request size marks a compaction without a model call. Content reappearing
after a compaction counts as re-acquisition; its volume per epoch estimates the working set the model
tries to hold (Lemma~4.1).

\paragraph{Escalation.}
$K$ is the patience parameter, the one we vary in the
evaluation; the novelty thresholds in the paper (\S\ref{sec:governor}) and the size drop that marks a compaction without a model call are fixed. After $K$ epochs without external progress, or $3K$ summarisation requests without an agent turn between them, the
governor answers every further agent and summarisation request of the session itself: with a final assistant message (soft mode), or with a
non-retryable request error (hard mode). The message is a diagnosis: it reports the
re-acquired volume per epoch, the context right after compaction and the largest request, and names the violated
clause (the working set does not fit above the floor, the floor alone reaches the trigger, or the record of completed
work is lost), in wording that harnesses do not classify as retryable.

\paragraph{Development loops.}
The governor escalated in all 60 loop runs. Across the 15 loops it
forwarded 86.7\% to 99.8\% fewer prompt tokens than the unguarded run, for example 735 thousand instead of 132 million
for Hermes. In hard mode all 30 runs ended. In soft mode 26 did; the exceptions are the
two opencode loops with a usable window of zero, where opencode compacts after any answer, the governor's included,
and keeps calling, but every call is answered locally and only seven requests reach the model. Its diagnosis names a clause that each loop
violates, most often a working set that does not fit above the floor (nine loops); for OpenClaw it
cannot see the counter reset.

\paragraph{Development controls.}
The governor never intervened in the 44 non-compacting control runs, nor in 24 of the 28 runs that compact and complete. The exceptions are four runs of
a pi session resumed at the upper edge of the history band (\S\ref{sec:history}): it completes only after
five compactions, and the re-reads between them carry no new information, so for three epochs it is
indistinguishable from a livelock. In a separate sensitivity check with $K = 4$, outside the main evaluation, this session
completes, and all 16 loop runs across 15 configurations still trigger intervention and end as they do with $K = 3$.
Intervention comes one epoch later in 15 of them; in the remaining OpenHands run, consecutive summarisation requests
form a single epoch, and intervention comes after 12 such requests instead of nine.

\paragraph{Interventions with GPT-5-mini.}
On the task of \S\ref{sec:real} ($K = 3$, hard mode, seeds 1 to 10 at $0.8\,\theta_{\mathrm{ref}}$ and
$1.25\,\theta_{\mathrm{ref}}$), the governor stopped all ten pi runs below the reference setting after four to seven epochs, because it estimated that
the inputs would exceed the trigger. It forwarded 32\% of the
prompt tokens of the unguarded runs. In separate unguarded runs of the same ten task instances at the same setting,
six succeeded, one livelocked, two reached other limits and one produced a wrong answer. The comparison shows a risk
of premature intervention; since the task seeds do not fix model sampling, we cannot determine which of the
interrupted runs would have completed. It stopped no run above the reference setting
that was still working toward an answer: the two it stopped, both in opencode, had written the correct answer and
then kept re-reading the accounts until three epochs passed without new information. Below the reference setting the governor never intervened in opencode or Hermes.
Successful pi runs below the reference setting can spend several epochs without new information before answering
(\S\ref{sec:real}). The proxy sees the same pattern during a genuine loop.

\paragraph{Stopping channels.}
A soft stop looks like success in all six harnesses' own status, so callers must look for the governor's marker; a
hard stop reaches the user in four, as Hermes truncates the error and OpenClaw shows only its own message.

\section{Full proofs}
\label{s:proofs}

\subsection{Conventions}
\label{app:conv}

Lemma~4.1, Theorem~4.2, Proposition~4.3, \S\ref{sec:guards}, Proposition~6.1 and Proposition~6.2 refer to the main text. Statements
numbered \ref{s:proofs}.$y$ are auxiliary results in this appendix. For each result of the paper we first give a precise
statement in which every hypothesis appears, then a proof. The mark~\impl\ highlights execution assumptions that affect the scope of a result.
Table~\ref{tab:status} lists the results and the hypotheses each proof uses.

\begin{table}[htbp]
\caption{Proof guide. The last column identifies assumptions used in the precise statements, including the execution rules and the conditions on guards.}
\label{tab:status}
\small
\begin{tabular}{@{}p{0.2\linewidth}p{0.47\linewidth}p{0.25\linewidth}@{}}
\toprule
Result & Precise form proved here & Key hypotheses \\
\midrule
Lemma 4.1 (1), (3) & Lemma~4.1 below, with explicit call bounds & (H1), (H2), (W) \\
Lemma 4.1 (2) & for agent calls after a compaction; $w_j > k$ only needed under semantics O & (H1), (W) \\
History band & Corollary~\ref{cor:band}, width $S^\ast - q$ & as Lemma 4.1 \\
Theorem 4.2 & (a) sufficiency for every run, (b) necessity for a post-compaction run, (c) polynomial time & --- \\
Proposition 4.3 & (i), (ii) as stated; (iii) for antichains $D$ when ties favour $\dn D$, (iv) for independent subgoals in any order & epoch model (E1)--(E3) \\
\S\ref{sec:guards} criterion & sufficiency for all bounds; necessity for all large bounds; exact for ``every choice of bounds'' & (G0), (G1) \\
Proposition 6.1 & as stated, for the implementation & recognition (R6) \\
Proposition 6.2 & with the window counted up to each agent request (Proposition~\ref{prop:nointerf}) & --- \\
\bottomrule
\end{tabular}
\end{table}

\subsection{The Formal Model}
\label{app:model}

\subsubsection{Contexts and Units}

\begin{adefinition}[Units and contexts]
A \emph{unit} $u$ has a size $|u| \in \mathbb{Z}_{>0}$ in tokens. A \emph{context} is a finite sequence of units
\[
  C = P \cdot h \cdot s_1 \cdots s_m , \qquad |C| = |P| + |h| + \textstyle\sum_{i} |s_i| ,
\]
where $P$ is the \emph{floor} with $|P| = p$, the same in every context of a run (system prompt, tool schemas and the
instruction files that the harness re-injects after compaction); $h$ is the \emph{head}, which is the task message
of size $q$ in a fresh session and, once the session has compacted, the most recent summary; and $s_1, \dots, s_m$
are the \emph{step units}, one per agent call, in the order in which they were appended.
\end{adefinition}

\subsubsection{Harness}

The harness has a compaction threshold $\theta$, a growth bound $g$ and a tail budget $k$. We write
$\tau := \theta - g$ for the \emph{trigger level}.

\begin{enumerate}[label=(H\arabic*),leftmargin=*]
\item \emph{Trigger.} Before each agent call, while $|C| > \tau$, the harness compacts. Each compaction is a
  model call (a summarisation call). \impl\ Rechecking $|C| > \theta - g$ after compaction can
  trigger another one before any agent call. Remark~\ref{rem:semO} treats the variant that compacts at
  most once per agent call.
\item \emph{Compaction.} $P \cdot h \cdot s_1 \cdots s_m$ becomes $P \cdot \sigma \cdot s_{i+1} \cdots s_m$,
  where $\sigma$ is a new summary and $i$ is the least index with $\sum_{i < i' \le m} |s_{i'}| \le k$. The
  \emph{retained tail} $T = s_{i+1} \cdots s_m$ is thus the longest suffix of the step units whose total size is at
  most $k$. \impl\ The harness cuts at a step boundary. If the newest step alone exceeds
  $k$ tokens, the tail is empty even though the budget allows up to $k$ tokens.
\item \emph{Agent call.} The request is the current context $R = C$. The model answers with one step unit $s$ and
  $C$ becomes $C \cdot s$, or it ends the run.
\item \emph{Bare harness.} Apart from compaction the harness has no stopping rule. Guards are added in
  Section~\ref{app:guards}.
\end{enumerate}

\noindent By (H1), every agent request satisfies $|R| \le \tau$.

\begin{aremark}[Semantics O]
\label{rem:semO}
Some harnesses compact once and then send the request whatever its size. Call this \emph{semantics O}. Under
semantics O, an agent request $R$ with $|R| > \tau$ immediately follows a compaction, and its step units then
form a retained tail of size at most $k$. We note below where this variant changes a result.
Harnesses also differ in how they cut the tail: pi, for instance, cuts at a turn boundary at or beyond $k$ tokens, so
its effective tail can exceed $k$. The model abstracts this; the scripted onsets of \S\ref{sec:onset} are computed with each harness's own
trigger rule, measurement point and tail accounting.
\end{aremark}

\subsubsection{Task, Working Sets and Fetch Steps}

The task is a finite partial order $(\Pi, \le)$ with $|\Pi| = n$. For $x \in \Pi$ and $X \subseteq \Pi$ we write
$\dn x = \{ y : y \le x \}$, $\up x = \{ y : x \le y \}$, $\dn X = \bigcup_{x \in X} \dn x$,
$\Inc(j) = \{ x : x \not\le j \text{ and } j \not\le x \}$, $\mx(X)$ and $\min(X)$ for the maximal and minimal
elements of $X$, and $\omega(X)$ for the width of the induced suborder on $X$ (the size of its largest antichain;
$\omega(\emptyset) = 0$). A \emph{down-set} is a set $e$ with $\dn e = e$.

Each subgoal $j$ has a finite set $W_j$ of \emph{items} (files, records, outputs). Each item $u$ has a
\emph{fetch step} $F(u)$: the step unit that consists of the tool call fetching $u$ and its result, of size
$a_u \ge 1$, the same each time $u$ is fetched. As in the paper, $w_j$ counts the items and the calls that fetch them:
\[
  w_j := \textstyle\sum_{u \in W_j} a_u .
\]
An item is \emph{present} in a context when the context contains a fetch step of it.

\begin{enumerate}[label=(W),leftmargin=*]
\item Working-set content enters a context only through fetch steps: the floor, the task message and every summary
  contain no fetch step. \impl\ Only the tail can preserve a fetch across compaction.
\end{enumerate}

\subsubsection{Ledger}

The model's knowledge of what is done is its \emph{believed set} $b \subseteq \Pi$, a down-set. A summary is
\emph{pointer-ledger, ledger-first} if it consists of a non-ledger part of size $s(\sigma)$ and one pointer of size
$\ell$ for each element of $\mx(b)$, where $b$ is the believed set when the summary is created:
\[
  |\sigma| = s(\sigma) + \ell \cdot |\mx(b)| ,
\]
and reading the summary restores $b = \dn(\text{pointers})$. When the model completes $j$, its step unit is the
\emph{completion record} of $j$. The ledger is \emph{lossless} if $b = e$ at every agent call, where $e$ is the set
of completed subgoals; this holds when each completion record stays in the context until a compaction and each
summary carries pointers to all of $\mx(e)$. Sections~\ref{app:lemma} and~\ref{app:joint} use a lossless ledger;
Section~\ref{app:lossy} drops losslessness.

\begin{enumerate}[label=(L3),leftmargin=*]
\item Every completion record has size at least $\ell$. (A hypothesis of Theorem~4.2.) Used only in Theorem~4.2(b); see
  Example~\ref{ex:L3}.
\end{enumerate}

\subsubsection{Cooperative Model}

\begin{enumerate}[label=(M\arabic*),leftmargin=*]
\item \emph{Selection.} At the first agent call of the run and at the first agent call after each completion, the
  model selects a minimal element of $\Pi \setminus b$. When there are several, the choice is adversarial: an
  arbitrary function of the whole history.
\item \emph{Commitment.} The model keeps the selected subgoal $j$ until it completes $j$. Example~\ref{ex:commit} shows that without commitment the feasibility results fail.
\item \emph{Fetch.} At an agent call of the work on $j$ at which some item of $W_j$ is not present, the model's
  step is the fetch step of one item of $W_j$ that is not present (which one is adversarial).
\item \emph{Completion.} At the first agent call of the work on $j$ at which every item of $W_j$ is present, the
  model's step is the completion record of $j$, and $j$ joins $e$ and $b$. If then $e = \Pi$, this step is also the
  model's final answer and the run ends. (The last clause is a convention \impl.)
\item \emph{No fabrication, no early stop.} The model takes no other agent steps.
\end{enumerate}

\noindent The \emph{work on $j$} is the interval of the run from the first compaction or agent call after the
selection of $j$ (or after the previous completion) up to and including the agent call that completes $j$.
Compactions between a completion and the next selection belong to the work on the next subgoal. During the work on
$j$ the completed set is constant; we denote it $e_j$.

\begin{aremark}[Final answer after the last write]
The scripted model of \S\ref{sec:testing} writes its result in a tool call and gives the final answer at the next request. A
compaction between the two can drop the record of the write; this is the Codex band of \S\ref{sec:repro} (frontier amnesia).
That phase lies outside the convention of (M4), and the results below concern the work up to the last completion.
\end{aremark}

\subsubsection{Runs and Liveness}

\begin{adefinition}
A \emph{run} is the finite or infinite sequence of model calls (agent and summarisation calls) together with the
completed set $e_t$ after each call. The run makes \emph{progress} at call $t$ if $e_t \supsetneq e_{t-1}$. A run is
a \emph{livelock} if it is infinite and makes progress only finitely often. It is \emph{bounded-waste} if it is
finite and its last calls make no progress because a counter stopped it. \textbf{P1} requires that, under weak
fairness of replies, every run eventually makes progress or escalates to a human. \textbf{P2} requires that, under
(M1)--(M5), every run makes progress until $e = \Pi$ and then ends. A livelock under (M1)--(M5) is
\emph{self-induced}.
\end{adefinition}

\noindent This appendix proves P2 under the hypotheses of Lemma~4.1(1),(3) and Theorem~4.2(a), and exhibits
self-induced livelocks under those of Lemma~4.1(2) and Theorem~4.2(b). It does not prove P1 for any harness.

\subsection{Working-Set Feasibility (Lemma 4.1)}
\label{app:lemma}

Throughout this section (H1)--(H4), (W) and (M1)--(M5) hold.

\begin{alemma}[Single copy]
\label{lem:single}
In every context of a run that starts from $P \cdot h_0$, every item has at most one fetch step.
\end{alemma}

\begin{proof}
The initial context has no fetch step by (W). An agent step appends a fetch step of $u$ only if $u$ is not present
(M3), so afterwards $u$ has exactly one. A compaction deletes step units and adds a summary, which contains no fetch
step by (W). No other operation changes the context.
\end{proof}

\noindent During the work on $j$, a \emph{$j$-step} is a step unit appended by an agent call of that work. Before
the completion record is appended, every $j$-step is a fetch step of an item of $W_j$ by (M2), (M3), (M5). Let $G$
denote the set of items whose fetch steps are present $j$-steps, and $J$ their total size.

\begin{alemma}[Present $j$-steps form a short suffix]
\label{lem:suffix}
At every point of the work on $j$ before the completion record is appended, the present $j$-steps form a suffix of
the step units of the context, they fetch pairwise distinct items of $W_j$, and $J \le w_j$.
\end{alemma}

\begin{proof}
At the start of the work there is no $j$-step. Appending a $j$-step preserves the suffix property. A compaction
replaces the step units by a suffix $T$ of them; if the present $j$-steps formed a suffix $X$ of the old step units,
then the $j$-steps of the new context are those of $T \cap X$, which is the shorter of the two suffixes $T$ and $X$
and hence a suffix of $T$. Distinctness follows from Lemma~\ref{lem:single}, and then
$J = \sum_{u \in G} a_u \le \sum_{u \in W_j} a_u = w_j$.
\end{proof}

\begin{alemma}[Tail retention]
\label{lem:tail}
At a compaction during the work on $j$: if $J \le k$, every present $j$-step is retained; if $J > k$, the retained
tail consists of $j$-steps only.
\end{alemma}

\begin{proof}
The tail $T$ is the longest suffix of the step units of size at most $k$ (H2), and the present $j$-steps form a suffix
$X$ of size $J$ (Lemma~\ref{lem:suffix}). If $J \le k$, $X$ is a suffix of size at most $k$, so $X \subseteq T$. If
$J > k$, then $T \ne X$ and $T$ cannot contain $X$, so $T$ is a proper suffix of $X$.
\end{proof}

\begin{presult}{Lemma 4.1 (Working-set feasibility, precise form)}
Let (H1)--(H4), (W) and (M1)--(M5) hold, fix a subgoal $j$ and a number $S \ge 0$, and consider the work on $j$.
\begin{enumerate}
\item If $w_j \le k$, $p + S + k + g \le \theta$, and every summary created during the work on $j$ has size at most
  $S$, then each compaction during the work is followed by an agent call, every item fetched by a $j$-step stays
  present until $j$ is completed, and the model completes $j$ within $|W_j| + 1$ agent calls of the work.
\item If every summary has size at least $S$ and $p + S + w_j + g > \theta$, then no agent request whose head is a
  summary has all of $W_j$ present. Hence, if the session has compacted before the model completes $j$, the model
  never completes $j$; in the bare harness the run is then infinite, $e$ stays constant from the selection of $j$
  on, and the run is a self-induced livelock. Moreover, after the first compaction, among any $|W_j| + 1$
  consecutive agent calls of the work some two are separated by a compaction.
\item If $w_j > k$, $p + S + w_j + g \le \theta$, and every summary created during the work on $j$ has size at most
  $S$, then each compaction during the work is followed by an agent call; at most one compaction during the work
  finds $J > k$, it leaves only $j$-steps in the tail, and no compaction follows it before completion; and the model
  completes $j$ within $2|W_j| + 1$ agent calls of the work.
\end{enumerate}
\end{presult}

\noindent Part (2) does not need $w_j > k$ under (H1); Remark~\ref{rem:semO2} shows that it needs $w_j > k$ under
semantics O. Part (2) is a statement about agent calls after a compaction: a fresh session whose head is the task
message is governed by $q$ instead of $S$ (Corollary~\ref{cor:band}).

\begin{proof}[Proof of (1)]
After a compaction during the work the context is $P \cdot \sigma \cdot T$ with $|\sigma| \le S$ and $|T| \le k$,
so its size is at most $p + S + k \le \tau$; the loop of (H1) stops after one compaction and an agent call follows.
By Lemma~\ref{lem:suffix}, $J \le w_j \le k$ at every compaction, so by Lemma~\ref{lem:tail} every compaction
retains all present $j$-steps, and $G$ never shrinks. At each agent call of the work at which some item of $W_j$ is
missing, (M3) appends the fetch step of a missing item, which is not in $G$, so $|G|$ grows by one. Unless $j$ is completed earlier (an item of $W_j$ may also be present through an older step),
after at most $|W_j|$ such calls $G = W_j$; at the next agent call every item of $W_j$ is present and (M4) completes $j$.
\end{proof}

\begin{proof}[Proof of (2)]
Let $R$ be an agent request whose head is a summary $\sigma$, so $|\sigma| \ge S$. By (H1), $|R| \le \tau$. If every
item of $W_j$ were present in $R$, then by (W) and Lemma~\ref{lem:single} $R$ would contain exactly one fetch step of
each item, of total size $w_j$, besides $P$ and $\sigma$, so $|R| \ge p + S + w_j > \tau$, a contradiction. After
the first compaction of a session the head is always a summary (H2), so no agent call after it completes $j$. By
(M2) and (M5) the model keeps working on $j$ and never ends the run, and the bare harness never stops it (H4). Each
harness therefore issues infinitely many model calls: either the loop of (H1) ends before every agent call, and
there are infinitely many agent calls, or from some point on it does not end, and there are infinitely many
summarisation calls. No call after the selection of $j$ makes progress. Since (M1)--(M5) hold, the livelock is
self-induced.

For the last claim, suppose that after the first compaction $|W_j| + 1$ consecutive agent calls of the work have no
compaction between them. Each of the first $|W_j|$ appends the fetch step of a missing item and nothing is removed,
so at the last of them every item is present, which contradicts the first claim.
\end{proof}

\begin{proof}[Proof of (3)]
Consider a compaction during the work. If $J \le k$, the post-compaction context has size at most
$p + S + k < p + S + w_j \le \tau$, using $k < w_j$. If $J > k$, the tail consists of $j$-steps of total size at
most $k$ (Lemma~\ref{lem:tail}), with the same bound. In both cases one compaction suffices and an agent call
follows. Call a compaction with $J > k$ \emph{clearing}.

Before the first clearing compaction every compaction retains all present $j$-steps (Lemma~\ref{lem:tail}), so $G$
never shrinks, and $|G|$ grows by one at each agent call that fetches. If no clearing compaction occurs, the argument
of part (1) completes $j$ within $|W_j| + 1$ agent calls.

After a clearing compaction the step units of the context are $j$-steps only, and they remain so until completion,
since every new step unit is a $j$-step. At every later trigger check of the work,
$|C| = p + |\sigma| + J \le p + S + w_j \le \tau$ by Lemma~\ref{lem:suffix}, so no further compaction occurs during
the work. Then $|G|$ grows by one at each agent call, and the model completes $j$ within $|W_j| + 1$ further agent
calls. At most $|W_j|$ fetching calls precede the clearing compaction, which gives the bound $2|W_j| + 1$.
\end{proof}

\begin{aremark}[Semantics O]
\label{rem:semO2}
Under semantics O, parts (1) and (3) hold with the same proofs, and the hypothesis $p + S + k + g \le \theta$ of
part (1) is not needed for completion (it keeps the requests at or below $\tau$). Part (2) holds under semantics O
when $w_j > k$: an agent request above $\tau$ immediately follows a compaction, so its step units form a tail of size
at most $k < w_j$ and cannot hold all of $W_j$, and every other agent request satisfies $|R| \le \tau$, where the
argument above applies. Without $w_j > k$, part (2) fails under semantics O: if $w_j \le k$ and the
post-compaction context exceeds $\tau$ while the tail holds all of $W_j$, the model completes $j$ in an oversized
request.
\end{aremark}

\begin{aremark}[Wording of parts (1) and (3)]
Part (1) keeps every item fetched since the work on $j$ began, which is what ``compaction keeps all of $W_j$ in the
tail'' needs. In part (3) a compaction with $J \le k$ may keep older step units in the tail; only the clearing
compaction leaves fetches of $W_j$ alone, and none follows it.
\end{aremark}

\begin{aexample}[Commitment (M2) is needed]
\label{ex:commit}
Let $\Pi = \{a, j, j'\}$ be an antichain, let each of $W_a, W_j, W_{j'}$ consist of $20$ distinct items with
$a_u = 1$, so $w = 20$, and let $k = 10$, $p = 0$, every summary have size $S = 1$, the task message have size $1$,
every completion record have size $1$, and $\tau = 21$. Parts (1)--(3) put $j$ and $j'$ under part (3):
$w > k$ and $p + S + w = 21 \le \tau$. Replace (M2) by re-selection at the first agent call after each compaction,
ties broken adversarially. The model completes $a$ without compaction (the context reaches $1 + 20 + 1 = 22$ after
the completion record). The compaction before the next call leaves $1 + 10 = 11$ tokens (the record and nine items of
$a$). The model selects $j$; after eleven fetches the context has $22 > \tau$ tokens and a clearing compaction leaves
the summary and ten items of $j$, $11$ tokens. The model now re-selects $j'$, whose eleventh fetch again triggers a
clearing compaction that leaves ten items of $j'$; it re-selects $j$, and so on forever. With (M2) the model keeps
$j$ after the first clearing compaction, fetches the ten missing items, reaches $21 \le \tau$ with all of $W_j$
present and completes $j$.
\end{aexample}

\begin{acorollary}[History dependence]
\label{cor:band}
Under the hypotheses of Lemma~4.1, let every summary have size exactly $S$, let $w_j > k$, and consider a fresh
session whose head is the task message of size $q$ and whose step units before the work on $j$ are empty.
\begin{enumerate}
\item If $p + q + w_j + g \le \theta$, the session does not compact during the work on $j$ and completes $j$.
\item If $p + S + w_j + g > \theta$, then in every session that has compacted before it completes $j$ (for example
  one resumed from a compacted context, or one in which earlier work filled the context), $j$ is never completed.
\end{enumerate}
Hence for every integer $\theta$ with $p + q + w_j + g \le \theta \le p + S + w_j + g - 1$ the outcome depends only
on whether the session has compacted. When $S > q$ there are exactly $S - q$ such values of $\theta$.
\end{acorollary}

\begin{proof}
(1) As long as no compaction has occurred, $|C| = p + q + J \le p + q + w_j \le \tau$ at every trigger check by
Lemma~\ref{lem:suffix}, so by induction no compaction occurs; $|G|$ grows by one per agent call and (M4) completes
$j$ after at most $|W_j| + 1$ agent calls. (2) is Lemma~4.1(2). The integer interval has
$(p + S + w_j + g - 1) - (p + q + w_j + g) + 1 = S - q$ elements.
\end{proof}

\subsection{Joint Load (Theorem 4.2)}
\label{app:joint}

Recall $X_j = \Inc(j) \cup \mx(\dn j \setminus \{j\})$ and $\kappa = \max_{j \in \Pi} [\, \ell\, \omega(X_j) + w_j \,]$.

\begin{alemma}[Frontier inclusion]
\label{lem:frontier}
If $e$ is a down-set and $j$ is minimal in $\Pi \setminus e$, then $\dn j \setminus \{j\} \subseteq e$ and
$\mx(e) \subseteq X_j$, so $|\mx(e)| \le \omega(X_j)$.
\end{alemma}

\begin{proof}
Every $y < j$ lies in $e$, by minimality of $j$ in $\Pi \setminus e$. Let $x \in \mx(e)$. We have $j \not\le x$,
since $j \le x \in e$ would put $j$ in the down-set $e$. If also $x \not\le j$, then $x \in \Inc(j)$. Otherwise
$x < j$, so $x \in \dn j \setminus \{j\} \subseteq e$, and $x$ is maximal in $\dn j \setminus \{j\}$ because it is
maximal in the larger set $e$; thus $x \in \mx(\dn j \setminus \{j\})$. So $\mx(e) \subseteq X_j$, and $\mx(e)$ is an
antichain.
\end{proof}

\begin{alemma}[The worst frontier is attained]
\label{lem:attained}
For $j \in \Pi$ let $M = \mx(\dn j \setminus \{j\})$, let $A$ be a maximum antichain of $X_j$, and let
$D = \dn(A \cup M)$. Then $D$ is a down-set, $j \notin D$, $j$ is minimal in $\Pi \setminus D$, and $\mx(D) = A$.
Consequently $\omega(X_j) = \max \{ |\mx(e)| : e \text{ a down-set with } j \text{ minimal in } \Pi \setminus e \}$.
\end{alemma}

\begin{proof}
$D$ is a down-set by construction. If $j \le z$ for some $z \in A \cup M$, then $z \in M$ is impossible ($z < j$), and
$z \in A$ is impossible: $z \in \Inc(j)$ contradicts $j \le z$, and $z \in M$ was excluded. So $j \notin D$. Every
$y < j$ lies below a maximal element of the finite set $\dn j \setminus \{j\}$, that is, below an element of $M$; so
$\dn j \setminus \{j\} \subseteq D$ and $j$ is minimal in $\Pi \setminus D$.

Every element of $D$ lies below an element of $A \cup M \subseteq D$, so $\mx(D) \subseteq A \cup M$.

Each $a \in A$ is maximal in $D$. Suppose $a < y$ with $y \in D$; then $a < z$ for some $z \in A \cup M$. The case
$z \in A$ contradicts that $A$ is an antichain. If $z \in M$, then $a < z < j$, so $a \in \dn j \setminus \{j\}$ but
$a \notin M$ (it lies strictly below $z$) and $a \notin \Inc(j)$; hence $a \notin X_j$, contradicting $A \subseteq X_j$.

No $m \in M \setminus A$ is maximal in $D$. Since $A$ is a maximum antichain of $X_j$ and $m \in X_j \setminus A$, the
set $A \cup \{m\}$ is not an antichain, so $m$ is comparable to some $a \in A$. If $a < m$, then $a < m < j$, and as
before $a \notin M$ and $a \notin \Inc(j)$, so $a \notin X_j$, a contradiction. Hence $m < a$ and $m$ is not maximal.

So $\mx(D) = A$. The final equality follows from Lemma~\ref{lem:frontier} ($\le$) and from $D$ ($\ge$).
\end{proof}

\begin{presult}{Theorem 4.2 (Joint load, precise form)}
Let (H1)--(H4), (W), (M1)--(M5) hold with a lossless pointer ledger and ledger-first summaries free of working-set
content: a summary created when the completed set is $e$ has size $s(\sigma) + \ell\,|\mx(e)|$. Let $k < w_j$ for
every $j \in \Pi$.
\begin{enumerate}[label=(\alph*)]
\item If $s(\sigma) \le s_0$ for every summary and $p + s_0 + g + \kappa \le \theta$, then every run from an initial
  context $P \cdot h_0$ ($h_0$ a task message or a summary without pointers, $e = \emptyset$) completes all $n$
  subgoals after finitely many model calls and ends.
\item If $s(\sigma) \ge s_0$ for every summary, (L3) holds, and $p + s_0 + g + \kappa > \theta$, then there is a run
  from a compacted initial context $P \cdot \sigma_0$ ($|\sigma_0| \ge s_0$, no pointers, $e = \emptyset$) that never
  completes the task. In the bare harness this run is a self-induced livelock.
\item $\kappa$ can be computed in time polynomial in $n$.
\end{enumerate}
In particular, if $s(\sigma) = s_0$ for every summary and (L3) holds, every post-compaction run completes the task if
and only if $p + s_0 + g + \kappa \le \theta$.
\end{presult}

\begin{proof}[Proof of (a)]
Consider the work on any subgoal $j$. The completed set is $e_j$ throughout, and $b = e_j$ because the ledger is
lossless. By (M1), $j$ is minimal in $\Pi \setminus e_j$, so Lemma~\ref{lem:frontier} gives
$|\mx(e_j)| \le \omega(X_j)$. Every summary created during the work therefore has size at most
$S_j := s_0 + \ell\,\omega(X_j)$, and $p + S_j + w_j + g \le p + s_0 + \kappa + g \le \theta$. Since $w_j > k$,
Lemma~4.1(3) applies with $S = S_j$: $j$ is completed within $2|W_j| + 1$ agent calls, each preceded by at most one
compaction. After $n$ such works $e = \Pi$ and the run ends by (M4).
\end{proof}

\begin{proof}[Proof of (b)]
Let $j^\ast$ attain the maximum in $\kappa$, and let $A$, $M$, $D$ be as in Lemma~\ref{lem:attained} for $j^\ast$.
The adversary resolves the ties of (M1) as follows: while $e \subsetneq D$, select a minimal element of
$D \setminus e$. Such an element $x$ is minimal in $\Pi \setminus e$: every $y < x$ lies in the down-set $D$, and
lies in $e$ by minimality of $x$ in $D \setminus e$. If one of the selected subgoals is never completed, the task is
never completed, and by (M2), (M5) and (H4) the run is again a self-induced livelock. Otherwise, after $|D|$ completions $e = D$, and $j^\ast$ is minimal in $\Pi \setminus D$
(Lemma~\ref{lem:attained}); the adversary selects $j^\ast$.

We show that no agent request $R$ of the work on $j^\ast$ has all of $W_{j^\ast}$ present. Let $\sigma$ be the head of
$R$. Either no compaction has occurred since the start, and $\sigma = \sigma_0$ with $|\sigma| \ge s_0$; set
$e' = \emptyset$. Or $\sigma$ was created by the last compaction before $R$, when the completed set was some
$e' \subseteq D$, and $|\sigma| \ge s_0 + \ell\,|\mx(e')|$. Every $x \in D \setminus e'$ was completed after that
compaction, so its completion record is still in $R$, and has size at least $\ell$ by (L3). If all of $W_{j^\ast}$
were present, $R$ would also contain fetch steps of total size $w_{j^\ast}$ (Lemma~\ref{lem:single}), distinct from
the completion records. Since $\mx(D) \subseteq \mx(e') \cup (D \setminus e')$ (an element of $\mx(D)$ that lies in
$e' \subseteq D$ is maximal in $e'$),
\[
  |R| \ge p + s_0 + \ell\,(|\mx(e')| + |D \setminus e'|) + w_{j^\ast}
      \ge p + s_0 + \ell\,|\mx(D)| + w_{j^\ast}
      = p + s_0 + \kappa > \theta - g ,
\]
using $|\mx(D)| = |A| = \omega(X_{j^\ast})$. This contradicts $|R| \le \tau$ (H1). So $j^\ast$ is never completed. By
(M2), (M5) and (H4), the run is infinite with $e = D$ from the selection of $j^\ast$ on, a self-induced livelock.
\end{proof}

\begin{proof}[Proof of (c)]
Compute the strict order $<$ from the input relation by transitive closure in $O(n^3)$ time. For each $j$, the set
$X_j$ is obtained in $O(n^2)$ time. By Dilworth's theorem~\cite{dilworth1950decomposition}, $\omega(X_j)$ equals the
least number of chains that cover $X_j$, and by Fulkerson's reduction~\cite{fulkerson1956note} this number is
$|X_j| - \nu(B_j)$, where $\nu(B_j)$ is the size of a maximum matching in the bipartite graph $B_j$ with vertex sets
$\{x' : x \in X_j\}$ and $\{x'' : x \in X_j\}$ and an edge $x'y''$ whenever $x < y$. A maximum matching is found by at
most $n$ augmenting-path searches of $O(n^2)$ time each. Over all $j$ this is $O(n^4)$.
\end{proof}

\begin{aremark}[Semantics O]
Part (a) holds under semantics O with the same proof. Part (b) also holds: an agent request above $\tau$
immediately follows a compaction, its step units form a tail of size at most $k < w_{j^\ast}$, and it cannot hold all
of $W_{j^\ast}$.
\end{aremark}

\begin{aexample}[(L3) is needed in part (b)]
\label{ex:L3}
Let $\Pi = \{1, 2, 3\}$ be an antichain, let each $W_x$ consist of two items with $a_u = 1$ ($w_x = 2$), and let
$k = 1$, $\ell = 10$, $p = 0$, $s_0 = 1$, $g = 1$, $\theta = 22$, every completion record of size $1 < \ell$. Then
$\omega(X_x) = 2$, $\kappa = 22$, and $p + s_0 + g + \kappa = 24 > \theta$. From $P \cdot \sigma_0$ with
$|\sigma_0| = 1$ every run fetches two items and writes one record per subgoal; its largest agent request has
$1 + 3 + 3 + 2 = 9 \le \tau = 21$ tokens, no compaction ever occurs, and the task is completed. Without (L3), the
records of completed work in the history can be cheaper than the pointers that the summary would need, and the
necessity half fails.
\end{aexample}

\begin{aremark}[The executions of \S\ref{sec:history}]
In the dynamic test of \S\ref{sec:history} the summary already carries the ledger before the next subgoal is attempted.
The obstruction in part (b) therefore applies directly to the compacted context. The scripted completion
writes (about 47 tokens) are shorter than $\ell$, so this experiment does not test the general necessity
argument for histories containing uncompressed writes.
\end{aremark}

\begin{aremark}[Scope of ``post-compaction run'']
Part (a) covers every run, fresh or compacted. Part (b) constructs a run whose initial context is already
compacted. A fresh session may complete a task that violates the inequality, before its first compaction, exactly as
in Corollary~\ref{cor:band}.
\end{aremark}

\subsection{Lossy Ledgers (Proposition 4.3)}
\label{app:lossy}

Proposition~4.3 uses the following epoch model, which makes the paper's description explicit. It
abstracts from token sizes: it fixes how many subgoals an epoch completes.

\begin{enumerate}[label=(E\arabic*),leftmargin=*]
\item Parameters: an integer $c \ge 1$ and $f \in [0, 1]$. The state at the start of epoch $t$ is the believed set
  $b_t$, a down-set; $b_1 = \emptyset$.
\item Epoch $t$: if $n - |b_t| \le c$, the model completes the remaining subgoals and the run ends; $T := t$.
  Otherwise the model completes exactly $c$ subgoals, one at a time, each a minimal element of $\Pi$ minus the
  current belief, chosen by a strategy that may depend on the whole history. The result is a down-set $b'_t$ with
  $|b'_t| = |b_t| + c < n$. A completion of an element that is truly done but not believed is a redo.
\item Compaction after epoch $t$: each pointer $x \in \mx(b'_t)$ survives independently with probability $f$,
  independently of the past; $b_{t+1} := \dn\{\text{surviving pointers}\}$, and the loss is
  $\Lambda_t := |b'_t| - |b_{t+1}|$.
\end{enumerate}

\noindent Let $\mathcal{G}_t$ be the history up to the start of epoch $t$ and $\mathcal{F}_t$ the history up to the
end of epoch $t$ before its compaction. For a down-set $D$ let
$\E\Lambda(D) := \sum_{x \in D} (1-f)^{|\up x \,\cap\, \mx(D)|}$ and $A_f := \max_D \E\Lambda(D)$ over all down-sets
$D$ of $\Pi$.

\begin{alemma}
\label{lem:loss}
$\E[\Lambda_t \mid \mathcal{F}_t] = \E\Lambda(b'_t)$.
\end{alemma}

\begin{proof}
Let $D = b'_t$ and $S \subseteq \mx(D)$ the surviving pointers. An element $x \in D$ lies in $\dn S$ if and only if
some $y \in S$ satisfies $x \le y$, that is, $S \cap \up x \ne \emptyset$. The set $\up x \cap \mx(D)$ is nonempty
for $x \in D$ (finiteness), and all its pointers fail with probability $(1-f)^{|\up x \cap \mx(D)|}$, given
$\mathcal{F}_t$. Summing over $x \in D$ gives the expected number of lost elements.
\end{proof}

\begin{alemma}[Chernoff lower tail]
\label{lem:chernoff}
If $Y \sim \Bin(N, r)$, $\mu = Nr$ and $0 \le c < \mu$, then $\Prob(Y \le c) \le \exp(-(\mu - c)^2 / (2\mu))$.
\end{alemma}

\begin{proof}
For $\lambda > 0$, Markov's inequality applied to $e^{-\lambda Y}$ gives
$\Prob(Y \le c) \le e^{\lambda c}\, \E e^{-\lambda Y} = e^{\lambda c} (1 - r + r e^{-\lambda})^N
\le \exp(\lambda c + \mu(e^{-\lambda} - 1))$, using $1 + z \le e^z$. If $c = 0$, letting $\lambda \to \infty$ gives
$\Prob(Y = 0) \le e^{-\mu} \le e^{-\mu/2}$. If $c > 0$, take $\lambda = \ln(\mu/c) > 0$ and write $c = (1-\delta)\mu$
with $\delta \in (0, 1)$; the exponent becomes $-\mu\,\varphi(\delta)$ with
$\varphi(\delta) = \delta + (1-\delta)\ln(1-\delta)$. Since $\varphi(0) = 0$ and
$\varphi'(\delta) = -\ln(1-\delta) \ge \delta$, we have $\varphi(\delta) \ge \delta^2/2$, so the bound is
$\exp(-\mu\delta^2/2) = \exp(-(\mu - c)^2/(2\mu))$.
\end{proof}

\noindent For independent indicators the lower-tail estimate is the classical Chernoff bound.
We give the proof above for completeness. See also~\cite{janson1990poisson}.

\begin{presult}{Proposition 4.3 (Lossy-ledger threshold, precise form)}
In the epoch model (E1)--(E3):
\begin{enumerate}[label=(\roman*)]
\item $A_f \ge \omega(\Pi)(1-f)$, with equality when $\Pi$ is an antichain.
\item If $A_f < c$, then under every strategy $\E[T] \le 1 + n/(c - A_f) \le (n + c)/(c - A_f)$.
\item Let $D \subseteq \Pi$ be an antichain with $\mu := |D|(1-f) > c$, and $q := \Prob(\Bin(|D|, 1-f) \le c)$. Under
  the strategy that, whenever $\dn D \not\subseteq b$, selects a minimal element of $\dn D \setminus b$, we have
  $\Prob(T > t) \ge (1 - q)^{t-1}$ for all $t \ge 1$, and
  \[
    \E[T] \ge 1 + 1/q \ge 1 + \exp\!\big((\mu - c)^2 / (2\mu)\big) .
  \]
  If $D \subseteq \mx(\Pi)$, the same bounds hold under every strategy.
\item If $\Pi$ is an antichain and $n(1-f) > c$, then under every strategy
  $\E[T] \ge \exp\big((n(1-f) - c)^2 / (2n(1-f))\big)$, which for fixed $c$ and $f < 1$ is $\exp(\Omega(n))$.
\end{enumerate}
\end{presult}

\noindent The antichain $D$ of the sketch in \S\ref{s:model} is a completed set, hence a down-set antichain ($D \subseteq \min(\Pi)$), whose
expected loss is $\E\Lambda(D) = |D|(1-f) = \mu$; part (iii) covers it and makes the adversarial order explicit.
Part (iii) holds for every antichain, whether or not it is a down-set.

\begin{proof}[Proof of (i)]
Let $A$ be a maximum antichain and $D = \dn A$. Every element of $D$ lies below an element of $A$, so
$\mx(D) \subseteq A$; every $a \in A$ is maximal in $D$, since $a < y \le a'$ with $a' \in A$ would contradict that $A$
is an antichain. So $\mx(D) = A$, and for $a \in A$ the term of $a$ is $(1-f)^{|\{a\}|} = 1-f$. The other terms are
nonnegative, so $A_f \ge \E\Lambda(D) \ge |A|(1-f)$. If $\Pi$ is an antichain, every subset $D$ is a down-set with
$\mx(D) = D$ and $\up x \cap D = \{x\}$, so $\E\Lambda(D) = |D|(1-f) \le n(1-f) = \omega(\Pi)(1-f)$.
\end{proof}

\begin{proof}[Proof of (ii)]
Let $X_t := n - |b_t|$ and $\delta := c - A_f > 0$. By (E2), $T = \min\{t : X_t \le c\}$ and
$\{T > t\} \in \mathcal{G}_t$. On $\{T > t\}$, $X_{t+1} = X_t - c + \Lambda_t$, and by Lemma~\ref{lem:loss}
$\E[\Lambda_t \mid \mathcal{G}_t] = \E[\E\Lambda(b'_t) \mid \mathcal{G}_t] \le A_f$, so
$\E[X_{t+1} \mid \mathcal{G}_t] \le X_t - \delta$. Let $Z_t := X_{t \wedge T} + \delta\,(t \wedge T)$. On
$\{T \le t\}$, $Z_{t+1} = Z_t$; on $\{T > t\}$, $\E[Z_{t+1} \mid \mathcal{G}_t] \le X_t - \delta + \delta(t+1) = Z_t$.
So $(Z_t)$ is a supermartingale, the ranking supermartingale of~\cite{chakarov2013probabilistic}, and
$\E Z_t \le Z_1 = n + \delta$. Since $X \ge 0$, $\delta\,\E[t \wedge T] \le \E Z_t \le n + \delta$, so
$\E[t \wedge T] \le 1 + n/\delta$ for all $t$, and by monotone convergence $\E[T] \le 1 + n/\delta$. Finally
$1 + n/\delta = (n + \delta)/\delta \le (n + c)/\delta$ because $\delta \le c$.
\end{proof}

\begin{proof}[Proof of (iii)]
Since $|D|(1-f) > c$, $|D| > c$ and $n > c$. Let $\tau_D := \min\{t : |D \setminus b_t| \le c\}$; then $\tau_D \ge 2$
because $b_1 = \emptyset$.

First, under the stated strategy, for every $t < \tau_D$ we have $b_t \subseteq \dn D$, $T > t$ and
$b'_t \subseteq \dn D$. By induction, let $b_t \subseteq \dn D$ and $|D \setminus b_t| > c$. Then
$n - |b_t| \ge |\dn D \setminus b_t| \ge |D \setminus b_t| > c$, so the run does not end in epoch $t$, and the
epoch makes $c$ completions while more than $c$ elements of $\dn D$ are not believed. A minimal element $x$ of
$\dn D \setminus b$ is minimal in $\Pi \setminus b$ (each $y < x$ lies in $\dn D$ and hence in $b$), so the strategy
can always select in $\dn D$; thus $b'_t \subseteq \dn D$ and $b_{t+1} \subseteq b'_t \subseteq \dn D$. Hence
$T \ge \tau_D$.

Next, on $\{\tau_D > t\}$, every $x \in D \cap b'_t$ satisfies $\up x \cap \mx(b'_t) = \{x\}$: if $x \le y \in b'_t$,
then $y \le d$ for some $d \in D$ because $b'_t \subseteq \dn D$, so $x \le d$, hence $x = d = y$ since $D$ is an
antichain. Therefore $x \in b_{t+1}$ if and only if the pointer of $x$ survives, and elements of $D \setminus b'_t$ are
not in $b_{t+1}$. Given $\mathcal{F}_t$,
\[
  |D \setminus b_{t+1}| = |D \setminus b'_t| + \textstyle\sum_{x \in D \cap b'_t} \xi_x
  \;\ge\; \textstyle\sum_{x \in D \setminus b'_t} \eta_x + \sum_{x \in D \cap b'_t} \xi_x =: Y ,
\]
where the $\xi_x$ are the independent $\mathrm{Bernoulli}(1-f)$ loss indicators of (E3) and the $\eta_x$ are fresh
independent $\mathrm{Bernoulli}(1-f)$ variables. $Y \sim \Bin(|D|, 1-f)$, so
$\Prob(|D \setminus b_{t+1}| \le c \mid \mathcal{F}_t) \le q$ on $\{\tau_D > t\}$. Hence
$\Prob(\tau_D > t+1) \ge (1-q)\,\Prob(\tau_D > t)$, and with $\Prob(\tau_D > 1) = 1$ we get
$\Prob(T > t) \ge \Prob(\tau_D > t) \ge (1-q)^{t-1}$. Summing,
$\E[T] = \sum_{t \ge 0} \Prob(T > t) \ge 1 + \sum_{t \ge 1} (1-q)^{t-1} = 1 + 1/q$ (with $1/q = \infty$ if $q = 0$).
Lemma~\ref{lem:chernoff} with $N = |D|$ and $r = 1-f$ gives $q \le \exp(-(\mu - c)^2/(2\mu))$.

If $D \subseteq \mx(\Pi)$, the identity $\up x \cap \mx(b'_t) = \{x\}$ holds for every $x \in D \cap b'_t$ under every
strategy, because $x$ is maximal in $\Pi$, and $T \ge \tau_D$ holds because $n - |b_t| \ge |D \setminus b_t|$. The
remaining steps are unchanged.
\end{proof}

\begin{proof}[Proof of (iv)]
Take $D = \Pi$ in (iii); it is an antichain contained in $\mx(\Pi)$, and $\mu = n(1-f)$. For fixed $c$ and $f < 1$,
$(n(1-f) - c)^2/(2n(1-f)) = n(1-f)/2 - c + c^2/(2n(1-f)) = \Omega(n)$.
\end{proof}

\noindent The union bound gives the corresponding high-probability form: under the strategy of (iii),
$\Prob(T \le t) \le (t-1)\,q$.

\begin{aremark}[Which quantity locates the cliff]
\label{rem:chain}
For an antichain, (ii) and (iv) meet at $n(1-f) = c$, that is, at the critical width $c/(1-f)$. For a general order
the upper bound is governed by $A_f$, which can be much larger than $\omega(\Pi)(1-f)$. If $\Pi$ is a chain of $n$
elements, then $\omega(\Pi) = 1$, while the pointer ledger holds the single pointer $\mx(b'_t)$ and loses the whole
believed prefix with probability $1-f$; so $A_f = n(1-f)$. The epoch process then needs
$m := \lceil (n - c)/c \rceil$ consecutive surviving compactions, and
$\E[T] = 1 + \sum_{i=1}^{m} f^{-i} \ge f^{-m}$, the expected waiting time for $m$ consecutive successes of probability
$f$. For fixed $c$ and $f < 1$ this is exponential in $n$ although the width is $1$. The critical width is therefore
the threshold for antichains, the case that the paper's experiments use; for other orders the proved threshold
quantity is $A_f$.
\end{aremark}

\subsection{Guards and Reset Graphs (\S\ref{sec:guards})}
\label{app:guards}

\begin{adefinition}[Guarded controller]
A \emph{guarded controller} consists of a finite control graph with states $Q$, an initial state $q_0$ and
transitions $\Delta$; a finite set $I$ of guards with bounds $B_i \in \mathbb{Z}_{\ge 1}$; and for each transition
$\delta \in \Delta$ a source $\src(\delta)$, a target $\tgt(\delta)$ and two disjoint sets
$\Dec(\delta), \Res(\delta) \subseteq I$ of guards it decrements and resets. (A transition that would do both is split
into two transitions through a fresh state; this changes neither strong connectivity nor the sets $\Dec$ and $\Res$
of a set of transitions.) A configuration is $(q, v)$ with $v_i \in \{0, \dots, B_i\}$. A transition $\delta$ is
\emph{executable} at $(q, v)$ if $\src(\delta) = q$ and $v_i \ge 1$ for every $i \in \Dec(\delta)$; it leads to
$(\tgt(\delta), v')$ with $v'_i = B_i$ for $i \in \Res(\delta)$, $v'_i = v_i - 1$ for $i \in \Dec(\delta)$, and
$v'_i = v_i$ otherwise. A \emph{run} is a finite or infinite sequence of executable transitions from $(q_0, B)$. An
attempt to take a decrementing transition at $v_i = 0$ is the guard firing: the run stops or escalates, so it ends.
\end{adefinition}

\noindent For $\Theta \subseteq \Delta$ let $\Dec(\Theta) = \bigcup_{\delta \in \Theta}\Dec(\delta)$ and
$\Res(\Theta) = \bigcup_{\delta \in \Theta}\Res(\delta)$. A nonempty $\Theta$ is \emph{strongly connected} if for all
$\delta, \delta' \in \Theta$ there is a path from $\tgt(\delta)$ to $\src(\delta')$ that uses only transitions of
$\Theta$; equivalently, some closed walk uses exactly the transitions of $\Theta$. It is \emph{reachable} if some
state of it is reachable from $q_0$ in the control graph. It is \emph{rearming} if $\Dec(\Theta) \subseteq \Res(\Theta)$.
A strongly connected set that decrements nothing is rearming.

\paragraph{What the model controls.} The paper's criterion quantifies over ``every model behaviour''. We use two
assumptions about how the controller abstracts a harness.
\begin{enumerate}[label=(G\arabic*),leftmargin=*,start=0]
\item \emph{Soundness.} Every run of the harness, under any model behaviour, maps to a run of the guarded
  controller.
\item \emph{Model freedom.} Every run of the guarded controller is produced by some model behaviour: whichever
  transitions leave the current state, the model can produce the event that selects any of them (a completed reply,
  a usage reading below a threshold, a successful or failing tool call, a request for more context). \impl
\end{enumerate}
Under (G0) termination of the controller implies termination of the harness; under (G1) a nonterminating run of the
controller is a model behaviour on which the harness does not terminate.

\begin{atheorem}[Reset-graph criterion, precise form of \S\ref{sec:guards}]
\label{thm:reset}
Consider a guarded controller.
\begin{enumerate}[label=(\alph*)]
\item If no reachable strongly connected set of transitions is rearming, every run is finite, for every choice of
  bounds.
\item Let $\Theta$ be a reachable, strongly connected, rearming set; let $\rho$ be a path from $q_0$ to a state
  $q \in \src(\Theta)$ and $\pi$ a closed walk from $q$ that uses exactly the transitions of $\Theta$. Then
  $\rho\pi^\omega$ is a run if and only if (i) $\rho\pi$ is executable from $(q_0, B)$, and (ii) for every
  $i \in \Dec(\Theta)$, each cyclic segment of $\pi$ between two consecutive resets of $i$ contains at most $B_i$
  decrements of $i$. Both conditions hold when $B_i \ge |\rho| + |\pi|$ for every $i$.
\item Hence the controller terminates for every choice of bounds if and only if no reachable strongly connected set
  of transitions is rearming.
\end{enumerate}
\end{atheorem}

\begin{proof}[Proof of (a)]
Suppose there is an infinite run $(q_0, v^0) \xrightarrow{\delta_1} (q_1, v^1) \xrightarrow{\delta_2} \cdots$. Since
$\Delta$ is finite, the set $\Theta_\infty$ of transitions that occur infinitely often is nonempty, and there is an
$N$ such that only transitions of $\Theta_\infty$ occur after step $N$. For $\delta, \delta' \in \Theta_\infty$ there
are an occurrence of $\delta$ after step $N$ and a later occurrence of $\delta'$; the segment of the run between them
is a path from $\tgt(\delta)$ to $\src(\delta')$ that uses only transitions of $\Theta_\infty$. So $\Theta_\infty$ is
strongly connected, and it is reachable because the run reaches it. By hypothesis it is not rearming: some
$i \in \Dec(\Theta_\infty) \setminus \Res(\Theta_\infty)$ exists. After step $N$ no transition resets $i$, so $v_i$
never increases, while a transition that decrements $i$ occurs infinitely often, each time requiring $v_i \ge 1$ and
lowering $v_i$ by one. After $v^N_i + 1$ such occurrences this is impossible, a contradiction.
\end{proof}

\begin{proof}[Proof of (b)]
Necessity of (i) is immediate. For (ii), every guard $i \in \Dec(\Theta) \subseteq \Res(\Theta)$ is reset somewhere in
$\pi$, so from the second lap on the cyclic segments of $\pi$ between consecutive resets of $i$ all occur, each
starting at $v_i = B_i$; a segment with more than $B_i$ decrements would reach a decrement at $v_i = 0$.

Sufficiency. By (i) the run reaches the end of the first lap. A guard $i \notin \Dec(\Theta)$ is never decremented
along $\pi$, so it never blocks. For $i \in \Dec(\Theta)$, after the first reset of $i$ in the first lap, the value
of $v_i$ before the $d$-th decrement since the last reset is $B_i - (d-1)$, which is at least $1$ when $d \le B_i$,
and $d \le B_i$ by (ii). Decrements before the first reset of $i$ belong to $\rho\pi$ and are covered by (i). A
transition is executable as soon as each guard it decrements is positive, so every transition of $\rho\pi^\omega$ is
executable.

If $B_i \ge |\rho| + |\pi|$ for all $i$, then before the $d$-th decrement of $i$ along $\rho\pi$ we have
$v_i \ge B_i - (d-1) \ge B_i - |\rho| - |\pi| + 1 \ge 1$, because each transition lowers $v_i$ by at most one and a
reset only raises it; this gives (i). Each cyclic segment of $\pi$ has at most $|\pi| \le B_i$ transitions; this gives
(ii).
\end{proof}

\begin{proof}[Proof of (c)]
The ``if'' direction is (a). For ``only if'', let $\Theta$ be reachable, strongly connected and rearming. A path
$\rho$ to a state of $\Theta$ exists by reachability, and a closed walk $\pi$ through all of $\Theta$ exists by strong
connectivity (concatenate the transitions of $\Theta$ in any order, joined by paths inside $\Theta$). With
$B_i = |\rho| + |\pi|$ for all $i$, part (b) gives the infinite run $\rho\pi^\omega$.
\end{proof}

\begin{aremark}[Monotonicity in the bounds]
If $B \le B'$ componentwise, every run under $B$ is a run under $B'$: by induction on the run, $v \le v'$ holds
componentwise, because resets set $v'_i = B'_i \ge B_i$ and decrements act alike. So ``for every choice of bounds''
in (c) can be read as ``for all sufficiently large bounds''.
\end{aremark}

\begin{aexample}[Fixed small bounds]
\label{ex:smallbound}
Let $Q = \{q, r, s\}$, one guard with $B_1 = 1$, and transitions $q \to r$ and $r \to s$ that decrement guard $1$
and $s \to q$ that resets it. The set of all three transitions is reachable, strongly connected and rearming. From
$(q, 1)$ the first transition leads to $(r, 0)$, where the second is not executable; every run is finite. With
$B_1 \ge 2$ the cycle runs forever. So for fixed bounds the criterion is sufficient for termination, and necessary
only under a condition on the bounds such as (ii) of Theorem~\ref{thm:reset}(b). In the guard loops that the paper
studies, each guard is decremented at most once per lap of the loop and reset in the same lap, so (ii) holds for
every $B_i \ge 1$.
\end{aexample}

\begin{aproposition}[Checking the criterion]
\label{prop:check}
Whether a reachable, strongly connected, rearming set exists can be decided in time polynomial in
$|Q| + |\Delta| + |I|$.
\end{aproposition}

\begin{proof}
Restrict the graph to the states reachable from $q_0$ and let $E$ be its set of transitions. Repeat: compute the
strongly connected components of $(Q, E)$; for each component $C$ whose set $E_C$ of internal transitions is
nonempty, if $\Dec(E_C) \subseteq \Res(E_C)$, report $E_C$; otherwise remove from $E$ every transition of $E_C$ that
decrements a guard in $\Dec(E_C) \setminus \Res(E_C)$. Stop when no component has an internal transition, and report
that no rearming set exists.

A reported $E_C$ is strongly connected (any two of its transitions are joined by paths inside the component) and
reachable, and rearming. Conversely, every reachable, strongly connected, rearming $\Theta$ stays inside $E$: initially
all its states are reachable; if $\Theta \subseteq E$, then $\Theta$ lies inside one component $C$, so
$\Theta \subseteq E_C$, and a removed transition decrements some $i \notin \Res(E_C) \supseteq \Res(\Theta)$, so it
cannot belong to $\Theta$ (else $i \in \Dec(\Theta) \subseteq \Res(\Theta)$). If the procedure stops without a report,
$E$ contains no strongly connected set, so no such $\Theta$ exists. Each round without a report removes at least one
transition, so there are at most $|\Delta|$ rounds of linear-time component computation and $O(|\Delta|\,|I|)$ set
operations.
\end{proof}

\begin{aremark}[Relation to size-change termination]
Give transition $\delta$ the size-change graph with a strict arc $i \to i$ for $i \in \Dec(\delta)$, a non-strict arc
$i \to i$ for $i \notin \Dec(\delta) \cup \Res(\delta)$, and no arc for $i \in \Res(\delta)$. A thread along an infinite
path is a guard that is eventually never reset, and it descends infinitely when that guard is decremented infinitely
often. Theorem~\ref{thm:reset}(a) is the size-change principle~\cite{lee2001size} for this class of graphs, which
have only self-arcs, over counters bounded below by zero, and part (c) states its completeness for this class. The
paper also relates the criterion to the reset-arc argument for agent loops of~\cite{bhardwaj2026bounded}; the proofs
above do not depend on either source.
\end{aremark}

\subsection{The Liveness Governor (Propositions 6.1 and 6.2)}
\label{app:governor}

\subsubsection{The Decision Procedure of the Implementation}

We model the evaluation version of the governor in the replication package. One governor instance serves one agent
session. It observes the requests sent to the chat-completion, messages and responses endpoints, processed one at a
time under a lock, in a total order $r_1, r_2, \dots$; requests to other endpoints are forwarded without being
observed. Each observed request $r$ has a class
\[
  \textit{cls}(r) \in \{\textsf{agent}, \textsf{comp}, \textsf{aux}\} :
\]
$\textsf{agent}$ if it declares tools; otherwise $\textsf{comp}$ if a summarisation keyword occurs in its role
sentence (the first sentence of the system prompt, or of the first user message if there is none), or in the first
sentence of a last user message that follows conversation history; otherwise $\textsf{aux}$ (title generation,
completion judges, unparsable bodies). Each request also has a token estimate $z(r)$ and a progress flag
$\textit{pr}(r)$, computed when the request is processed: $\textit{pr}(r)$ holds if $r$ carries a tool result whose call
identifier the governor has not seen and whose never-seen lines make up at least a fraction $0.1$ of its characters
(over stripped nonempty lines) and at least $64$ characters, or a tool call, not seen before, whose name or command
marks it as a write and whose effect key (tool name and canonical arguments) is new in the session. Progress is
scanned in $\textsf{agent}$ and $\textsf{comp}$ requests, not in $\textsf{aux}$ requests.

The state is $(E, L, F, Z, Q, X)$: the epoch counter, the epoch of the last progress event, a flag ``compaction since
the last agent request'', the size of the last agent request, the number of consecutive compaction requests, and the
escalation flag; initially $(0, 0, \textit{false}, \bot, 0, \textit{false})$. With $K \ge 1$ and drop ratio $0.6$,
request $r$ is processed as follows.
\begin{enumerate}[label=(D\arabic*),leftmargin=*]
\item $\textsf{aux}$: the state is unchanged and $r$ is forwarded.
\item $\textsf{comp}$: if $\neg F$ then $E \gets E + 1$; $F \gets \textit{true}$; $Q \gets Q + 1$; if
  $\textit{pr}(r)$ then $L \gets E$.
\item $\textsf{agent}$: if $F$ then $F \gets \textit{false}$, else if $Z \ne \bot$ and $z(r) < 0.6\,Z$ then
  $E \gets E + 1$; $Q \gets 0$; $Z \gets z(r)$; if $\textit{pr}(r)$ then $L \gets E$.
\item Decision for $\textsf{agent}$ and $\textsf{comp}$, after (D2) or (D3): if $X$, answer $r$ locally; else if
  ($\textsf{agent}$ and $E - L \ge K$) or ($\textsf{comp}$ and $Q \ge 3K$), set $X \gets \textit{true}$ and answer $r$
  locally; else forward $r$.
\end{enumerate}
A forwarded request is sent upstream with its body unchanged. A request answered locally receives the diagnosis, as
a final assistant message (soft mode) or as a non-retryable error (hard mode).

\begin{enumerate}[label=(R6),leftmargin=*]
\item \emph{Recognition.} The governor recognises the compactions of a harness if every compaction either issues at
  least one request of class $\textsf{comp}$ or makes the next agent request smaller than $0.6$ times the previous
  one.
\end{enumerate}
\noindent Under (R6), each compaction event (a maximal run of compactions without an agent request in between)
advances $E$ by at least one.

\subsubsection{Bounded Waste}

\begin{presult}{Proposition 6.1 (Bounded waste, precise form)}
For every sequence of requests, that is, for any model behaviour and any harness, let $r^\ast$ be the last request
with $\textit{pr}(r^\ast)$ (the session start if there is none), and let $e_0$ be the value of $L$ after it. Then:
\begin{enumerate}
\item every agent request after $r^\ast$ whose epoch (the value of $E$ after (D3)) is at least $e_0 + K$ is answered
  locally;
\item every compaction request processed with $Q \ge 3K$, that is, the $3K$-th or later of a run of compaction
  requests without an agent request between them, is answered locally;
\item once a request is answered locally, every later agent and compaction request is answered locally, and
  auxiliary requests are always forwarded.
\end{enumerate}
Consequently the agent requests forwarded after $r^\ast$ have epochs in $\{e_0, \dots, e_0 + K - 1\}$, the compaction
requests forwarded after $r^\ast$ have epochs in $\{e_0, \dots, e_0 + K\}$, and at most $3K - 1$ consecutive
compaction requests are forwarded. Under (R6), a harness that keeps compacting without progress is stopped at its
first agent request after $K$ compaction events, or at the $3K$-th compaction request of a run without agent
requests, whichever comes first.
\end{presult}

\begin{proof}
After $r^\ast$ no request has $\textit{pr}$, so $L = e_0$ from then on, since only (D2) and (D3) change $L$ and only
when $\textit{pr}$ holds. (1) At an agent request with $E \ge e_0 + K$ and $X$ false, the condition $E - L \ge K$ of
(D4) holds, so the request is answered locally; if $X$ is already true, it is answered locally as well. (2) is the
second disjunct of (D4). (3) $X$ is never reset, and (D1) forwards $\textsf{aux}$ requests unconditionally.

For the consequences, the claim on agent requests is (1). For compaction requests, let $r$ be the first request
after which $E \ge e_0 + K + 1$; it suffices to show that $r$ is answered locally, since every later request then is
by (3). $E$ grows only at (D2) with $F$ false or at a size drop in (D3). In the second case $r$ is an agent request of
epoch at least $e_0 + K$, answered locally by (1). In the first case $E = e_0 + K \ge 1$ before $r$, so some
non-auxiliary request precedes $r$. The last one, $a$, is an agent request: a compaction request would have left $F$
true, and only agent requests set $F$ to false. Its epoch is $e_0 + K > e_0$, and $E$ is nondecreasing, so $a$ comes
after $r^\ast$ and was answered locally by (1); hence $X$ is true at $r$. The bound on consecutive compaction requests
is (2). Under (R6), $K$ compaction events after $r^\ast$ raise $E$ to at least $e_0 + K$, and the next agent request is
answered locally by (1).
\end{proof}

\begin{aremark}[Scope]
The bound counts epochs, not requests: a harness may issue any number of agent requests within one epoch. Loops that
never compact, and loops of auxiliary requests, are not bounded by the governor. The progress flag is the governor's
own notion: an adversarial model can keep it true, for instance by issuing writes with ever new arguments, and then
the run is not stopped. The proposition therefore bounds waste after the last event that the governor counts as
progress; it is not a proof of P1.
\end{aremark}

\subsubsection{No Interference}

The epoch of an event is the value of $E$ at the request that carries it. Proposition~6.2 needs the window of $K$
epochs to be counted up to each agent request, because the governor decides at the agent request, before it sees
the requests that follow.

\begin{aexample}[A window that closes after the decision]
\label{ex:window}
Let $K = 3$. An agent request $a_1$ carries a new tool result ($L = 0$); then follow a compaction request ($E = 1$),
an agent request without progress, a compaction request ($E = 2$), an agent request without progress, a compaction
request ($E = 3$), an agent request $a_4$ without progress, and an agent request $a_5$ that carries a new tool result.
Every window of three consecutive epochs, $\{0, 1, 2\}$ and $\{1, 2, 3\}$, contains an event ($a_1$, respectively
$a_5$). At $a_4$, however, $E - L = 3 \ge K$, so the governor escalates at $a_4$, before $a_5$ arrives.
\end{aexample}

\begin{aproposition}[No interference, precise form of Proposition~6.2]
\label{prop:nointerf}
Suppose that (N1) at every agent request $r$, some request $r' \preceq r$ with $\textit{pr}(r')$ has epoch at least
$E(r) - K + 1$, or $E(r) < K$, where $E(r)$ is the epoch of $r$; that is, every agent request arrives less than $K$
epochs after the last progress event; and (N2) no $3K$ compaction requests arrive without an agent request between
them. Then the governor forwards every request, with its body unchanged.

A sufficient condition for (N1) is that every $K - 1$ consecutive epochs contain a progress event (for $K \ge 2$).
\end{aproposition}

\begin{proof}
By induction over the requests, $X$ stays false. At an agent request $r$, (N1) gives $L \ge E(r) - K + 1$ after (D3)
(or $E(r) < K$, whence $E(r) - L \le E(r) < K$, as $L \ge 0$), so $E - L < K$. At a compaction request, (N2) gives
$Q \le 3K - 1$. So neither disjunct of (D4) fires, and every agent and compaction request is forwarded; auxiliary
requests are forwarded by (D1).

For the sufficient condition, let $r$ be an agent request with $E(r) \ge K$. The epochs
$E(r) - K + 1, \dots, E(r) - 1$ are $K - 1$ consecutive epochs that all ended before $r$, since epoch $E(r)$ began
before $r$. One of them contains a progress event, at a request before $r$ with epoch at least $E(r) - K + 1$.
\end{proof}

\begin{aremark}[The cooperative model]
If every completion of the cooperative model issues a write whose effect is new in the session, the write is a
progress event at the next request. Proposition~\ref{prop:nointerf} then shows that the governor never interferes as
long as some subgoal is completed in every $K - 1$ consecutive epochs and (N2) holds. A fetch that passes the
novelty test need not fall in the epoch in which the subgoal completes: under Lemma~4.1(3) the items may first be
fetched before the clearing compaction and fetched again, without novelty, after it. The guarantee for the
cooperative model is therefore stated through writes.
\end{aremark}

\begin{aremark}[Transport]
The body of a forwarded request is sent upstream byte for byte. The transport recomputes or drops hop-by-hop
headers (host, content length, connection and accepted encodings), and relays the response's status, content type and
body.
\end{aremark}

\end{document}